\pdfoutput=1
\documentclass[letterpaper]{article} 
\usepackage[preprint]{aaai2027}
\makeatletter
\def\copyright@on{T}
\def\copyright@text{Accepted at the 41st AAAI Conference on Artificial Intelligence (AAAI-27).}
\makeatother
\usepackage[hyphens]{url}  
\usepackage{graphicx} 
\usepackage{natbib}  
\usepackage{caption} 
\usepackage{amsmath}
\usepackage{amssymb}
\usepackage{multirow}
\usepackage{booktabs}

\title{\textit{SHIFT}: Variance-aware Flow Transport in Gene Space for Single-Cell Perturbation Response Prediction}
\author{
    Yucheng Guo\equalcontrib\thanks{Corresponding authors.},
    Haotian Zhang\equalcontrib,
    Jun Wang,
    Bozhen Hu,\\
    Chonghang Ye,
    Yujie Yang,
    Qirong Yang\footnotemark[2],
    Xiaoming Zhang\footnotemark[2]
}
\affiliations{
    BioMap Research
}

\begin{document}

\maketitle
\pagestyle{plain}
\thispagestyle{plain}

\begin{abstract}
Predicting how a cell's transcriptome responds to a perturbation, such as a gene knockdown, a drug, or a cytokine, is a central task for virtual cell models. Most recent methods treat it as distribution matching: they move a population of control cells toward the perturbed population and train with a population-level loss such as maximum mean discrepancy (MMD). Such losses constrain the population as a whole but say little about the response of each gene, so a model can satisfy them while predicting nearly the same response for every perturbation. Single-cell data are also zero-inflated: about half of all expression values are exactly zero, and a continuous generative model cannot produce them.
We present \textbf{SHIFT} (\textbf{S}et-level \textbf{H}igh-dimensional \textbf{I}n-silico \textbf{F}low \textbf{T}ransport), a flow-matching model that transports observed control cells to perturbed cells directly in gene expression space. SHIFT conditions the flow on perturbation priors from biological networks and protein language models, fused either by summation or by a learned attention query. Fold-change losses keep the predicted responses from collapsing toward an average, and a separately trained hurdle decoder restores exact zeros and per-gene variance.
We evaluate SHIFT on genetic, small-molecule, and cytokine screens. In few-shot cell-line transfer on the Replogle screen, SHIFT scores best on most of the selected metrics, including the VCC~2026 score. On the Tahoe and IREA screens, which test unseen cell lines and unseen cytokines, it recovers the true differentially expressed (DE) genes better than the baselines. Our analysis also brings out two failure modes that aggregate metrics hide: response collapse, in which distinct perturbations receive nearly identical predictions, and poor modeling of the exact zeros that account for much of the variance in single-cell data.
\end{abstract}


\section{Introduction}
A virtual cell model aims to predict how a cell's transcriptome changes after an intervention, such as silencing a gene, adding a drug, or applying a cytokine.
Doing this \emph{in silico} for interventions that have never been tested is a central goal of recent virtual-cell efforts~\cite{bunne2024how,rood2024toward}.
Experiments alone cannot get there, because the number of possible perturbations multiplied by the number of cellular contexts far exceeds what any screen can measure.
A model that generalizes would let biologists rank targets before running experiments and explore combinations that no screen covers~\cite{rood2024toward}.

Most training data come from pooled CRISPR screens read out by single-cell RNA sequencing, with Perturb-seq as the standard example~\cite{replogle2022mapping,norman2019exploring,adamson2016multiplexed}.
The Replogle atlas alone profiles more than $2.5$ million cells~\cite{replogle2022mapping}, yet even its genome-wide screen covers only one cell line and one kind of perturbation.

Early methods predict a single profile rather than a population.
scGen~\cite{lotfollahi2019scgen} and CPA~\cite{lotfollahi2023predicting} add a linear perturbation vector to a cell embedding, and GEARS~\cite{roohani2024predicting} uses a graph network over the Gene Ontology to reach unseen perturbations.
Foundation models such as scGPT~\cite{cui2024scgpt} and scFoundation~\cite{hao2024scfoundation} feed pretrained embeddings into a GEARS-style head, yet none of them beats a simple linear baseline, and on unseen perturbations none beats the training mean~\cite{ahlmann2025deep}.

More recent work predicts whole populations, moving the distribution of control cells onto the perturbed one~\cite{klein2025cellflow,adduri2025state,yuan2026perturbdiff,yu2026scdfm} so that cell-to-cell variation becomes part of the prediction.
The architectures differ, but most of these models judge a match through an aggregate statistic such as MMD or the closely related energy distance.

We see four problems with this setup.
The first is the representation. A flow that runs in $50$ principal components (PCs) can only produce profiles inside that subspace, and because PCA keeps the directions of largest variance, which highly expressed genes dominate~\cite{townes2019feature}, genes with modest but real responses fall outside it.
The second is the starting point. Models that generate from Gaussian noise ignore that a perturbed population lies close to its control.
The third is the objective. In high dimensions, MMD and energy distance mostly track the mean shift and the total spread, which high-variance genes dominate, so a model can match them while putting the variance on the wrong genes; these statistics also lose power as the dimension grows~\cite{reddi2015decreasing} and can disagree with sample quality~\cite{theis2016note}.
Combined with a compressed space that silently drops low-expression genes, such a loss lets the model settle on the mean response and lose the per-gene structure that DE analysis relies on, much as pixel-wise $L_2$ losses gave blurry averages in image generation~\cite{isola2017image,ledig2017photo,larsen2016autoencoding}.
The fourth problem is the zeros. Roughly half of all expression values are exactly zero, but a continuous flow cannot put mass at zero, so its cells get the wrong zero rate and per-gene variance.

\begin{figure*}[t]
  \centering
  \includegraphics[width=\linewidth]{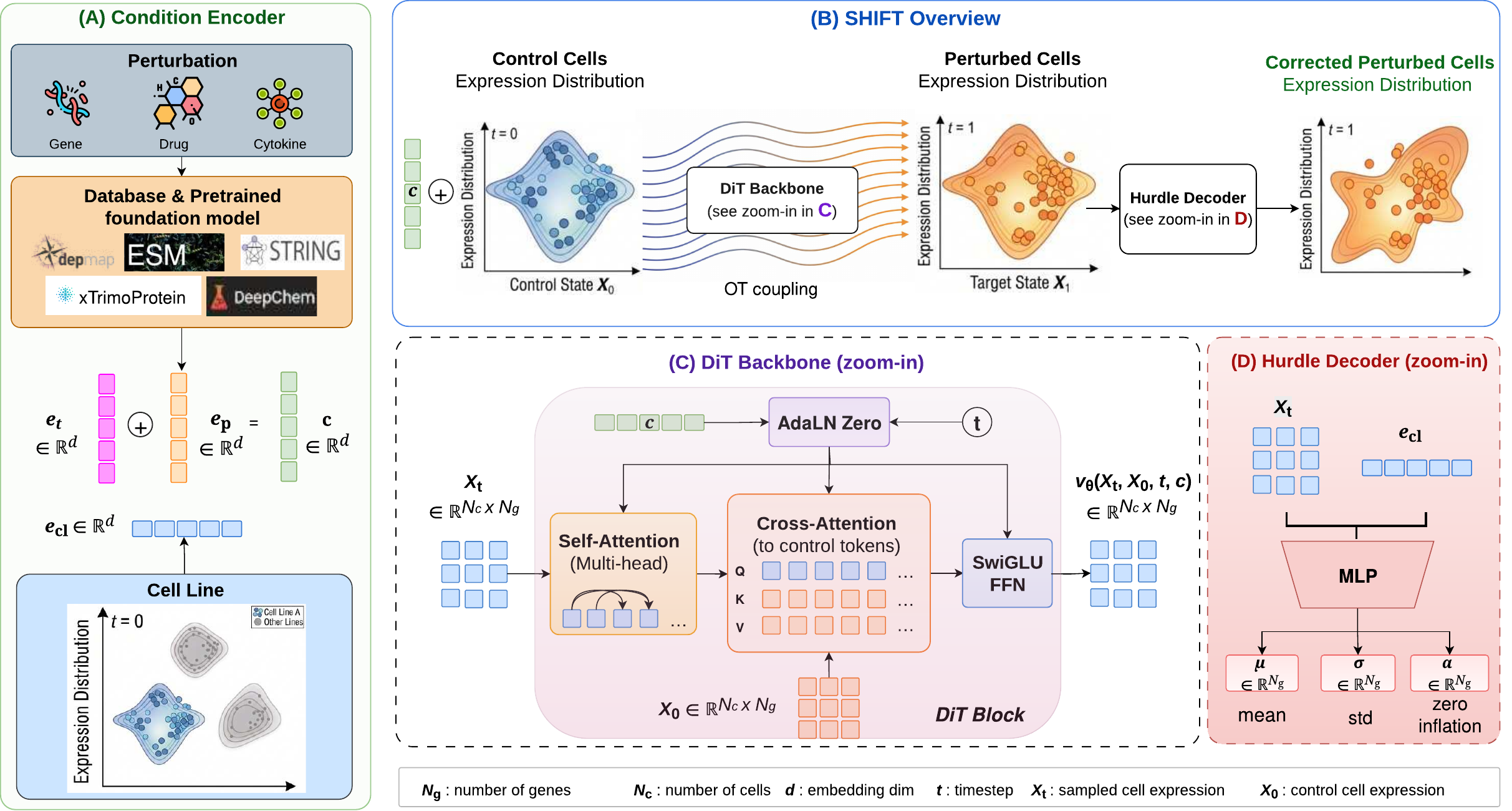}
  \caption{Overview of \textbf{SHIFT}.
    \textbf{(A)} A perturbation (gene, drug, or cytokine) is encoded from pretrained models and biological databases into a prior token $e_p$, which is added to the timestep embedding to form the conditioning vector $c$.
    \textbf{(B)} A DiT backbone transports the control population $X_0$ to the perturbed population $X_1$ along an optimal-transport coupling; a separately trained hurdle decoder then recalibrates the predicted cells.
    \textbf{(C)} Each DiT block applies self-attention over cells and optional cross-attention to the control cells, and is modulated by $c$ through adaLN-Zero.
    \textbf{(D)} The hurdle decoder maps the mean of the predicted cells and a cell-line embedding to a per-gene mean, standard deviation, and zero rate.}
  \label{fig:arch}
\end{figure*}

SHIFT (Figure~\ref{fig:arch}) is designed around these four problems.
It transports a matched set of control cells to the perturbed population by flow matching~\cite{lipman2023flow,tong2024improving}, working directly on the measured genes rather than in a PCA or autoencoder space.
The flow starts from the observed control cells, extra losses act on each perturbation's fold change, and a hurdle decoder puts the zeros back.
Our contributions are as follows.
\begin{itemize}
  \item \textbf{Two failure modes.} We show that models with low aggregate error give nearly the same response to every perturbation, and that a continuous flow produces too few zeros ($31\%$ against $52\%$ in real cells) and the wrong per-gene variance.
  \item \textbf{A recipe for both.} Fold-change losses keep the responses of different perturbations apart, and a post-hoc hurdle decoder restores zeros and per-gene spread. The same decoder helps other models only on DE overlap; their VCC~2026 score does not improve, while that of SHIFT does.
  \item \textbf{Controlled design studies.} We compare gene space with PCA and learned latents, biological priors with learned perturbation identities, and summation with attention fusion of priors, and we study model and data scaling.
  \item \textbf{Results.} SHIFT leads the identity and DE metrics in few-shot cell-line transfer on Replogle, and it recovers the true DE genes best on Tahoe and IREA.
\end{itemize}

\section{Background and Related Work}
\paragraph{Distribution-level perturbation models.}
Several recent methods predict the perturbed distribution from a control population (Appendix~\ref{app:design}).
CellOT~\cite{bunne2023cellot} learns a neural optimal-transport (OT) map for each perturbation, and Departures~\cite{chi2026departures} builds a neural Schr\"odinger bridge with control initialization, minibatch OT, and discrete gene activation.
CellFlow~\cite{klein2025cellflow} runs OT flow matching in $50$--$100$ PCs, and STATE~\cite{adduri2025state} maps a control set to a perturbed set in a single pass, trained with MMD.
PerturbDiff~\cite{yuan2026perturbdiff} and scDFM~\cite{yu2026scdfm} both generate from noise, the first by diffusion over kernel mean embeddings of distributions and the second by flow matching in gene space with an MMD loss.
Concurrent work explores simpler denoising models (OCOO-T~\cite{jiang2026ococt}), endpoint transport in a latent space (SCALE~\cite{chen2026scale}), and in-context models with a per-token hurdle decoder (Stack~\cite{dong2026stack}).
SHIFT combines control-to-perturbed transport in gene space with fold-change losses against response collapse, and its hurdle head recalibrates the flow's own cells instead of decoding each token.

\paragraph{Perturbation representations.}
A genetic perturbation targets a gene, so it can be encoded with protein language models~\cite{lin2023evolutionary,esm2024cambrian,chen2024xTrimoProtein} or with network resources such as STRING~\cite{szklarczyk2023string} and the Cancer Dependency Map (DepMap)~\cite{tsherniak2017defining}.
Each method above relies on a single source. Which source works best, and how to combine several, has received little attention for generative perturbation models, and our prior ablation looks at this question directly.

\section{Method}

\subsection{Problem Setup}
Each cell is a normalized expression profile $x\in\mathbb{R}^{G}_{\geq0}$ over $G$ genes, labeled with its perturbation $p$ and its cell line.
Each (perturbation, cell line) pair gives one perturbed population, and each cell line has one control population.
A training example draws $S$ cells from each of two matched populations of the same cell line: a control set $\mathcal{C}_p=\{x_0^{(i)}\}_{i=1}^{S}$ and a perturbed set $\mathcal{T}_p=\{x_1^{(j)}\}_{j=1}^{S}$, with empirical distributions $\mu_{\mathcal{C}_p}$ and $\mu_{\mathcal{T}_p}$.
Sequencing destroys the cell, so the two sets are unpaired.
Given $\mathcal{C}_p$ and a prior $e_p$ for $p$, we want a generator whose output set $\widehat{\mathcal{T}}_p$ satisfies $\mu_{\widehat{\mathcal{T}}_p}\approx\mu_{\mathcal{T}_p}$ for each gene, not only in aggregate.
Table~\ref{tab:notation} in the appendix lists the notation.

\subsection{Set-Level Velocity Flow Matching in Gene Space}
We model the map from control to perturbed cells as a continuous normalizing flow: a time-dependent velocity field $v_\theta$ whose ODE carries $\mu_{\mathcal{C}_p}$ to $\mu_{\mathcal{T}_p}$ over $t\in[0,1]$.
Flow matching (FM)~\cite{lipman2023flow} fits this field without simulating the ODE, by regressing it onto a conditional vector field along a fixed path between the two endpoints.
With $x_0\!\sim\!\mu_{\mathcal{C}_p}$, $x_1\!\sim\!\mu_{\mathcal{T}_p}$, and $t\!\sim\!\mathcal{U}[0,1]$, the linear path and its vector field are
\begin{equation}
  x_t=(1-t)\,x_0+t\,x_1,\qquad u_t=x_1-x_0 ,
\end{equation}
and $v_\theta$ is regressed onto $u_t$:
\begin{equation}
  \mathcal{L}_{\mathrm{FM}}=\mathbb{E}_{t,x_0,x_1}\big\|\,v_\theta(x_t,t,e_p,\mathcal{C}_p)-(x_1-x_0)\,\big\|_2^2 .
  \label{eq:fm}
\end{equation}
Here $v_\theta$ is a diffusion transformer (DiT)~\cite{peebles2023scalable} conditioned on $e_p$, with self-attention across the cells of a set. An optional cross-attention layer in each block can also read the encoded control set $\mathcal{C}_p$; results with and without it are close (Appendix~\ref{app:xattn}).
Predicting the velocity is essential: regressing $x_1$ directly fails (Table~\ref{tab:arch}, E03).
The population-level losses below need predicted cells during training. The linear path gives a one-step estimate in closed form, without integration,
\begin{equation}
  \hat{x}_1=\big[x_t+(1-t)\,v_\theta(x_t,t,e_p,\mathcal{C}_p)\big]_{+},
  \label{eq:endpoint}
\end{equation}
clamped to be non-negative.
This estimate is used only inside the training losses.
At test time we integrate $\mathrm{d}x/\mathrm{d}t=v_\theta(x,t,e_p,\mathcal{C}_p)$ from $t{=}0$ to $t{=}1$ with $20$ Euler steps. We write the resulting predicted cells as $\hat{x}_1^{(n)}$, as for the one-step estimate; $10$ steps give nearly the same cells.

\subsection{Optimal-Transport Pairing}
Eq.~\eqref{eq:fm} needs pairs $(x_0,x_1)$, but the cells are unpaired.
Any coupling with the right marginals carries $\mu_{\mathcal{C}_p}$ to $\mu_{\mathcal{T}_p}$, but with independent pairing the paths cross, so the learned field is curved and hard to integrate in few steps~\cite{tong2024improving}.
As in CellFlow~\cite{klein2025cellflow}, we therefore re-pair each minibatch by entropic OT with a squared Euclidean cost, solved by Sinkhorn iterations, and match each perturbed cell to a control cell sampled from the plan (Appendix~\ref{app:ot}).

\subsection{Perturbation Priors and Their Fusion}
Each perturbation has $R$ frozen, column-$z$-scored representations $\{e_r\in\mathbb{R}^{D_r}\}_{r\in\mathcal{R}}$.
On Replogle, our default model uses two sources: a STRING graph embedding of protein interactions and a DepMap co-dependency profile of gene function.
Table~\ref{tab:rep} tests a pool of four sources (the protein language models ESM-2, ESM-C, and xTrimoProtein, plus STRING), and Appendix~\ref{app:prior} a pool of five.
Each source is mapped to a $d$-dimensional token by its own encoder,
\begin{equation}
  h_r=\mathrm{MLP}_r\!\big(\mathrm{LN}_r(e_r)\big)\in\mathbb{R}^{d},\quad r\in\mathcal{R},
\end{equation}
with a binary mask $m_r\!\in\!\{0,1\}$ for perturbations that lack source $r$.
SHIFT offers two ways to fuse the tokens.
The default sums them, $e_p=\sum_{r}m_r h_r$; all results outside Table~\ref{tab:rep} and Appendix~\ref{app:prior} use this option.
The alternative pools them with a learnable query $q\in\mathbb{R}^{d}$ by masked multi-head attention with $H$ heads. For head $k$, with $Q^k{=}qW_Q^k$, $K_r^k{=}h_rW_K^k$, $V_r^k{=}h_rW_V^k$, and $W_Q^k,W_K^k,W_V^k\in\mathbb{R}^{d\times d/H}$,
\begin{align}
  \alpha_r^{k}&=\frac{\exp\!\big(\langle Q^k,K_r^k\rangle/\sqrt{d/H}+\log m_r\big)}{\sum_{r'}\exp\!\big(\langle Q^k,K_{r'}^k\rangle/\sqrt{d/H}+\log m_{r'}\big)},\\
  e_p&=
  \begin{cases}\mathrm{LN}\big([\,o^{1};\dots;o^{H}\,]\,W_O\big), & \sum_r m_r > 0, \\ \mathbf{0}, & \sum_r m_r = 0,
  \end{cases}
  \label{eq:fusion}
\end{align}
where $o^k=\sum_r\alpha_r^{k}V_r^{k}$ and $W_O\!\in\!\mathbb{R}^{d\times d}$.
The $\log m_r$ term removes a missing source exactly, and the zero branch handles a perturbation with no source at all, which matches the unconditional input used for guidance below.
Because the keys depend on the perturbation, attention can down-weight a weak source for each perturbation instead of averaging it in.
Unlike concatenation, both options are invariant to the order and number of sources, so comparing them isolates learned weighting.

\subsection{Conditioning and Classifier-Free Guidance}
The conditioning vector $c=\mathrm{TE}(t)+e_p$, the sum of a timestep embedding and the prior, modulates every DiT block through adaLN-Zero; the flow sees the cell line only through its control cells.
During training, $e_p$ is set to $\mathbf{0}$ with probability $0.1$, which trains an unconditional branch for classifier-free guidance (CFG)~\cite{ho2022classifier}. At inference we integrate the guided velocity
\begin{equation}
  \tilde{v}=v_\theta(\cdot\,,\mathbf{0})+s\,\big(v_\theta(\cdot\,,e_p)-v_\theta(\cdot\,,\mathbf{0})\big),
  \label{eq:cfg}
\end{equation}
with guidance scale $s$. A larger $s$ separates perturbations more but lowers aggregate fidelity; we use $s{=}1.5$, the best trade-off in our sweep (Appendix~\ref{app:guid}).

\subsection{Composite Objective}
Eq.~\eqref{eq:fm} constrains the velocity one point at a time.
Three further losses act on the predicted set $\widehat{\mathcal{T}}_p$ formed by $\hat{x}_1$ (Eq.~\eqref{eq:endpoint}) and on its pseudobulk fold change $\hat{\delta}=\tfrac1S\!\sum_j\hat{x}_1^{(j)}-\tfrac1S\!\sum_i x_0^{(i)}$; the true fold change $\delta$ is defined in the same way from $\mathcal{T}_p$.

The first loss matches the two populations as a whole. It is the energy distance~\cite{szekely2013energy}, a distance-based special case of MMD~\cite{gretton2012kernel}; we write it $\mathcal{L}_{\mathrm{MMD}}$ to match the ablation labels:
\begin{equation}
  \mathcal{L}_{\mathrm{MMD}}=2\,\mathbb{E}\lVert \hat x_1-x_1\rVert-\mathbb{E}\lVert \hat x_1-\hat x_1'\rVert-\mathbb{E}\lVert x_1-x_1'\rVert,
  \label{eq:mmd}
\end{equation}
where $\hat x_1,\hat x_1'$ are independent draws from $\widehat{\mathcal{T}}_p$ and $x_1,x_1'$ from $\mathcal{T}_p$.

The second loss matches how the effect is distributed across genes. It uses Lin's concordance correlation coefficient (CCC)~\cite{lin1989concordance}, which, unlike Pearson correlation, also penalizes a mismatch in scale. With means, variances, and covariance taken over genes, and $b$ indexing the $B$ sets of a minibatch,
\begin{align}
  \rho_c(\hat\delta,\delta)&=\frac{2\,\mathrm{cov}(\hat\delta,\delta)}{\mathrm{var}(\hat\delta)+\mathrm{var}(\delta)+(\bar{\hat\delta}-\bar\delta)^2},\label{eq:ccc}\\
  \mathcal{L}_{\mathrm{CCC}}&=1-\tfrac1B\textstyle\sum_{b}\rho_c(\hat\delta_b,\delta_b).
\end{align}

The third pair of losses keeps the effect from shrinking: one penalizes the ratio of norms, the other the residual,
\begin{equation}
  \mathcal{L}_{\delta\text{n}}=\tfrac1B\!\sum_b\!\Big(1-\tfrac{\lVert\hat\delta_b\rVert}{\lVert\delta_b\rVert+\varepsilon}\Big)^{\!2},\quad
  \mathcal{L}_{\delta\text{m}}=\tfrac1B\!\sum_b\!\lVert\hat\delta_b-\delta_b\rVert_2^2 ,
\end{equation}
with $\varepsilon{=}10^{-6}$.

The total loss is a weighted sum,
\begin{equation}
  \begin{aligned}
    \mathcal{L}=\ &\lambda_{\mathrm{fm}}\mathcal{L}_{\mathrm{FM}}+\lambda_{\mathrm{mmd}}\mathcal{L}_{\mathrm{MMD}}+\lambda_{\mathrm{ccc}}\mathcal{L}_{\mathrm{CCC}}\\
    &+\lambda_{\delta\text{n}}\mathcal{L}_{\delta\text{n}}+\lambda_{\delta\text{m}}\mathcal{L}_{\delta\text{m}},
  \end{aligned}
  \label{eq:total}
\end{equation}
with all $\lambda{=}1$.

\subsection{Hurdle Recalibration}
\label{sec:hurdle}
The losses above constrain the population and its mean shift, but not the shape of each gene's distribution across cells. A continuous flow gets one part of that shape wrong by construction: it never puts mass exactly at zero.
Let $z_g$ be the probability that gene $g$ is zero, and $\mu_g,\sigma_g$ its mean and standard deviation in the cells where it is expressed. Then
\begin{equation}
  \mathrm{Var}[x_g]=(1-z_g)\,\sigma_g^{2}+z_g(1-z_g)\,\mu_g^{2}.
  \label{eq:hurdlevar}
\end{equation}
Without zeros the second term vanishes, and since about half of all values are zero, such a model cannot match per-gene variance. Modeling this term is what makes SHIFT variance-aware.

Within a cell line, a gene's spread and zero rate depend largely on its mean, so both can be predicted.
After training the flow, we fit a head $g_\phi$ that maps a set mean $\bar{x}$ and a cell-line embedding $\mathrm{cl}$ to $(\mu,\sigma,z)$, using training conditions and control cells only; no gradient reaches $v_\theta$.
It minimizes $\mathcal{L}_{\mathrm{hur}}=-\mathbb{E}_{x,g}[\log p_g(x_g)]$ with
\begin{equation}
  p_g(x)=
  \begin{cases}
    z_g, & x=0,\\
    \frac{1-z_g}{\Phi(\mu_g/\sigma_g)}\,\mathcal{N}(x\mid\mu_g,\sigma_g^2), & x>0,
  \end{cases}
  \label{eq:hurdlenll}
\end{equation}
where the standard normal CDF $\Phi$ normalizes the Gaussian on $x>0$.
Unlike the zero-inflated negative binomial of scVI~\cite{lopez2018deep}, which models counts and ties part of its zeros to the mean and dispersion, this hurdle model~\cite{finak2015mast} produces zeros only through $z_g$, so the zero rate and the spread are learned separately, in the $\log(1{+}x)$ space of the flow.

At inference, $g_\phi$ reads the mean $\bar{\hat{x}}_1$ of the predicted cells $\{\hat{x}_1^{(n)}\}$, never the ground truth, and recalibrates them into the final cells
\begin{equation}
  \tilde{x}_1^{(n)}=\big[\mu+\eta^{(n)}\odot\sigma\big]_{+},\quad
  \eta^{(n)}=\big(\hat{x}_1^{(n)}-\bar{\hat{x}}_1\big)/\sigma_{\hat{x}},
  \label{eq:recal}
\end{equation}
where $\sigma_{\hat{x}}$ is their per-gene standard deviation.
Each entry is then set to zero with probability $z_g$, and a per-gene rescaling restores the mean $\bar{\hat{x}}_1$ without refilling the zeros. A head trained on control cells alone gives the same results (Appendix~\ref{app:hurdle}).
Because each gene is only standardized, the cell-to-cell structure of the flow survives: the correlation among top DE genes after recalibration matches that between two halves of the real cells ($0.60$ vs.\ $0.59$), and it vanishes if the standardized values are replaced with independent noise, so this structure comes from the flow, not the head.

\section{Experiments}

\begin{figure*}[t]
  \centering
  \includegraphics[width=\textwidth]{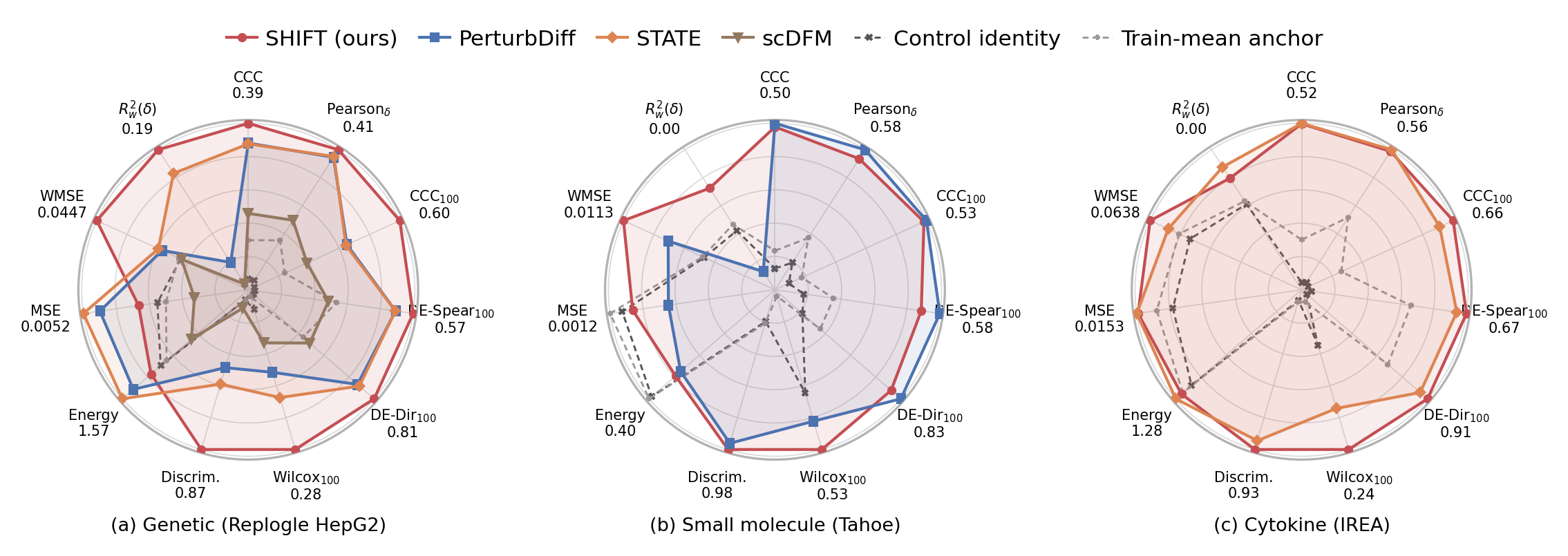}
  \caption{Comparison on (a) Replogle, (b) Tahoe, and (c) IREA. Each axis is scaled to the best value in its panel (shown under the axis), so the best model sits on the rim; error axes are inverted, and negative $R^2_w(\delta)$ is set to zero.}
  \label{fig:radar}
\end{figure*}

\subsubsection{Datasets and splits.}
We use three screens.
\emph{Replogle} is a genome-scale CRISPRi screen over four cell lines (K562 and RPE1~\cite{replogle2022mapping}; Jurkat and HepG2~\cite{nadig2025trade}). Following STATE~\cite{adduri2025state}, we hold out HepG2 but keep $30\%$ of its perturbations in training, so the transfer to HepG2 is few-shot rather than zero-shot. We also hold out Jurkat, K562, and RPE1 in turn.
\emph{Tahoe-100M}~\cite{zhang2025tahoe} profiles about $1{,}100$ small molecules in $50$ cancer cell lines, five of which we hold out.
\emph{IREA}, the Immune Dictionary~\cite{cui2024dictionary}, is an \emph{in vivo} cytokine screen across $17$ mouse lymph-node immune populations; we hold out $7$ of its $40$ cytokines as unseen ligands.
All models on a screen use the same genes: $6{,}642$ on Replogle and $2{,}000$ highly variable genes on Tahoe and IREA.
Appendix~\ref{app:data} gives split sizes and the terms under which each dataset is used.

\subsubsection{Metrics.}
Most metrics compare the predicted and true pseudobulk fold changes. \texttt{ccc} and \texttt{ccc100} are Lin's CCC over all genes and over the $100$ genes with the largest true change, and Pearson$_\delta$ is the corresponding Pearson correlation.
\texttt{wilcox100} is the overlap between the top $100$ DE genes found by a Wilcoxon test in the prediction and in the data, and \texttt{dir100} is the fraction of these genes that change in the right direction.
Discrimination (\texttt{discrim}) asks whether a prediction is closer to its own perturbation than to the others; $0.5$ is chance and $1$ is perfect.
\texttt{WMSE} and $R^2_w(\delta)$ weight the error toward each perturbation's DE genes~\cite{mejia2025diversity}, so that a prediction that ignores the perturbation scores $R^2_w(\delta)\le0$.
We also report MSE, energy distance, the \texttt{cell-eval} metrics~\cite{adduri2025state}, and the VCC~2026 score~\cite{vcc2026}. Appendix~\ref{app:metrics} gives full definitions.

\subsubsection{Implementation details.}
All models are trained on 8 GPUs. The backbone is a DiT with $d{=}768$ and 12 layers (about $85$M parameters); with the prior encoders and the hurdle head, the full model has $225$M parameters, the count we use throughout. Hyperparameters (Appendix~\ref{app:xattn}) stay fixed across ablations except for the component being tested. The appendices and items numbered A1, A2, \ldots\ follow the references.

\subsubsection{Comparison across three perturbation types.}
We compare SHIFT with three distribution-level models, STATE~\cite{adduri2025state}, PerturbDiff~\cite{yuan2026perturbdiff}, and scDFM~\cite{yu2026scdfm}, and with two references that ignore the perturbation altogether: the unchanged control cells (\emph{control identity}), and the average shift seen in the training cell lines (\emph{train-mean}).

Replogle is our main benchmark: it is large enough to train every baseline and to support the analyses below, so we run SHIFT on all $6{,}642$ genes and retrain each baseline on the same genes with its published recipe, over three seeds.
SHIFT is outermost on nearly every axis of Figure~\ref{fig:radar}(a), and its gain in top-DE concordance over each baseline holds perturbation by perturbation, with large effect sizes in paired tests (Appendix~\ref{app:sota}).
The exceptions are energy distance and MSE, on which even the references that ignore the perturbation score well while falling to the center on discrimination: low aggregate error says little about whether a model can tell perturbations apart.
We also attached the hurdle head to every baseline and added CellFlow (in $100$ PCs, official recipe) and a perturbation-specific mean-transfer baseline (Appendix~Table~\ref{tab:hurdle_all}).
The head raises \texttt{wilcox100} for every model by restoring exact zeros, but it lifts the VCC~2026 score~\cite{vcc2026} only for SHIFT, from at most zero to $0.55$ at $s{=}1.0$ and $0.44$ at $s{=}2.0$, while no baseline exceeds $0.23$: a step that keeps each gene's mean cannot fix a wrong fold change.
Mean transfer has a lower \texttt{WMSE} than SHIFT but needs each perturbation to be measured in another cell line.

Tahoe and IREA test whether these results carry over to drugs and cytokines. On these two screens we compare with one strong baseline each.
On Tahoe we use PerturbDiff through the checkpoint that its authors trained on this dataset, so the baseline is tuned by its own authors rather than by us; we score it on our test conditions with our own code. On IREA we train SHIFT and STATE from scratch, three seeds each, and test on unseen cytokines.

On IREA, SHIFT is ahead on all four top-DE metrics, on discrimination, and on \texttt{WMSE}. The two tie on global CCC and MSE, and STATE does better on energy distance and on $R^2_w(\delta)$, which is negative for both (Figure~\ref{fig:radar}c).
On Tahoe, averaged over three SHIFT seeds, SHIFT is better on \texttt{wilcox100}, energy distance, and \texttt{WMSE}, PerturbDiff is better on the top-DE correlations and DE direction, and the two tie on discrimination (Appendix~\ref{app:other}).

\begin{table}[t]
  \centering
  {\small
  \setlength{\tabcolsep}{0.9pt}
  \begin{tabular}{@{}lccccc@{}}
    \toprule
    variant & disc. & ccc & wilcox & WMSE$\downarrow$ & eng.$\downarrow$ \\
    \midrule
    E00 SHIFT & $\mathbf{.877}_{{\pm}.002}$ & $\mathbf{.608}_{{\pm}.009}$ & $\mathbf{.286}_{{\pm}.005}$ & $\mathbf{4.40}_{{\pm}.67}$ & $1.97_{{\pm}.03}$ \\
    \midrule
    E01 $-$CFG & $.873_{{\pm}.006}$ & $.591_{{\pm}.003}$ & $.274_{{\pm}.001}$ & $4.43_{{\pm}.12}$ & $2.26_{{\pm}.08}$ \\
    E02 $-$OT & $.863_{{\pm}.003}$ & $.570_{{\pm}.011}$ & $.276_{{\pm}.003}$ & $5.61_{{\pm}.06}$ & $2.02_{{\pm}.04}$ \\
    E03 endpt & $.510_{{\pm}.000}$ & $.025_{{\pm}.001}$ & $.155_{{\pm}.001}$ & $148.9_{{\pm}.6}$ & $53.5_{{\pm}.2}$ \\
    E04 FM & $.805_{{\pm}.006}$ & $.487_{{\pm}.013}$ & $.269_{{\pm}.002}$ & $7.29_{{\pm}.03}$ & $\mathbf{1.69}_{{\pm}.02}$ \\
    E05 $-$MMD & $.871_{{\pm}.014}$ & $.572_{{\pm}.054}$ & $.270_{{\pm}.015}$ & $5.42_{{\pm}1.6}$ & $2.44_{{\pm}.27}$ \\
    E06 $-$CCC & $.875_{{\pm}.008}$ & $.600_{{\pm}.014}$ & $.280_{{\pm}.001}$ & $5.12_{{\pm}.85}$ & $2.08_{{\pm}.04}$ \\
    E07 $-$$\delta$ & $.846_{{\pm}.015}$ & $.565_{{\pm}.037}$ & $.273_{{\pm}.007}$ & $4.95_{{\pm}1.0}$ & $1.84_{{\pm}.02}$ \\
    E08 $-$prior & $.519_{{\pm}.005}$ & $.343_{{\pm}.020}$ & $.171_{{\pm}.011}$ & $9.87_{{\pm}.08}$ & $2.73_{{\pm}.02}$ \\
    E09 73M & $.864_{{\pm}.007}$ & $.569_{{\pm}.011}$ & $.276_{{\pm}.002}$ & $5.53_{{\pm}.63}$ & $2.06_{{\pm}.02}$ \\
    E10 $-$hurd. & $.875_{{\pm}.003}$ & $.600_{{\pm}.005}$ & $.030_{{\pm}.003}$ & -- & $2.28_{{\pm}.02}$ \\
    \bottomrule
  \end{tabular}}
  \caption{Ablations on Replogle: each row removes or replaces one component of SHIFT (mean${\pm}$std, three seeds); E01--E10 are run with cross-attention (Appendix~\ref{app:xattn}). disc., ccc, wilcox, eng.: \texttt{discrim}, \texttt{ccc100}, \texttt{wilcox100}, energy; \texttt{WMSE} in $10^{-2}$; --: not computed; $\downarrow$: lower is better; \textbf{bold}: best.}
  \label{tab:arch}
\end{table}

\subsubsection{Distributional fidelity.}
\begin{figure}[t]
  \centering
  \includegraphics[width=\columnwidth]{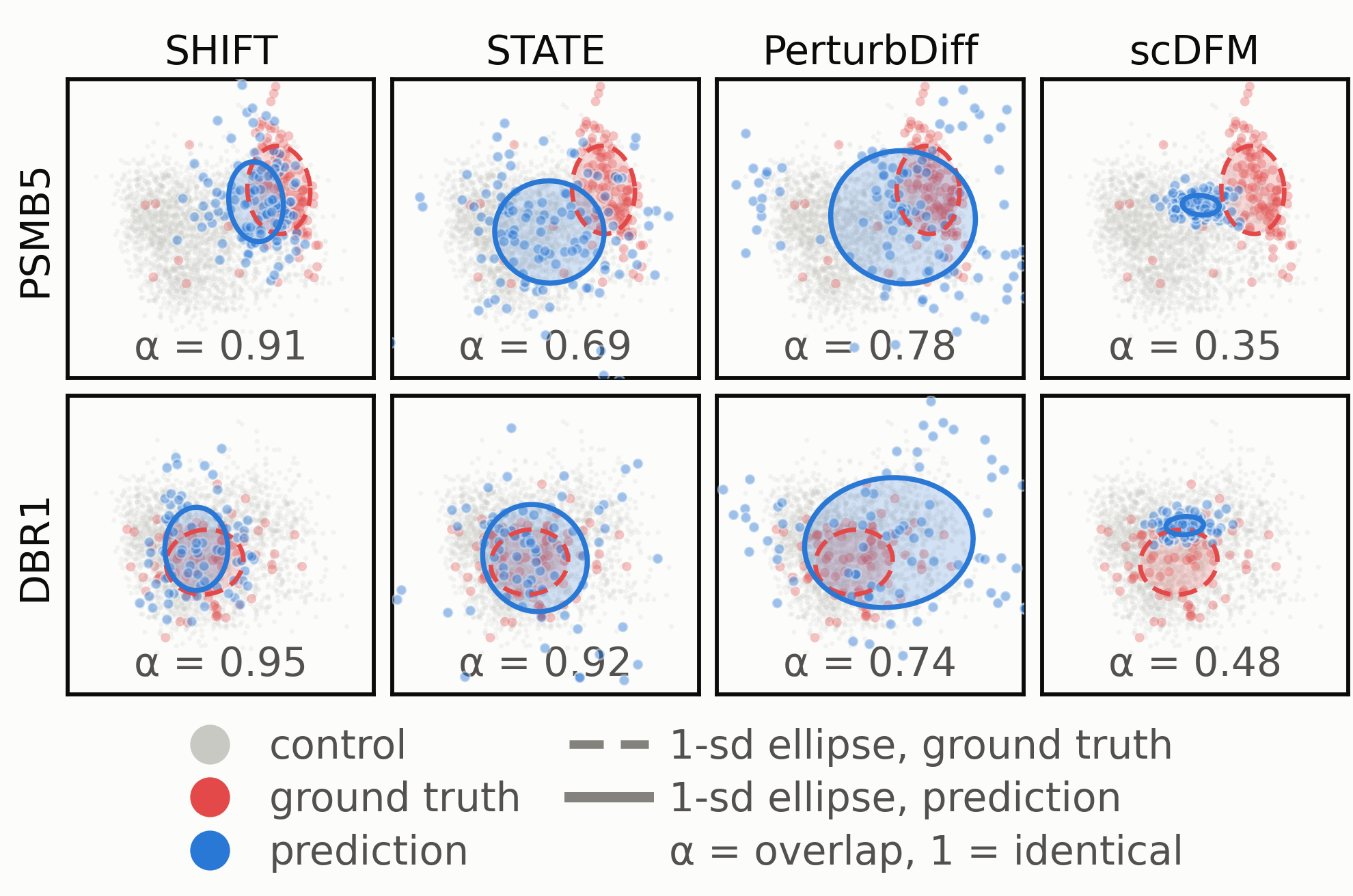}
  \caption{Predicted cells in the control PCA frame for two held-out perturbations (rows) and four models (columns). Gray: control; red: real perturbed; blue: predicted; ellipses: one standard deviation.}
  \label{fig:pca}
\end{figure}

Scores of the mean shift cannot tell us whether a prediction reproduces the \emph{shape} of the perturbed population.
On Replogle, we therefore project real and predicted cells into PCs fitted on the control cells alone, so that all models share one frame, and measure agreement by $\alpha$, the Bhattacharyya coefficient between Gaussians fitted to the two clouds ($1$ for identical, $0$ for disjoint).
SHIFT has the highest $\alpha$ on both perturbations in Figure~\ref{fig:pca} (\texttt{PSMB5}, \texttt{DBR1}), while PerturbDiff spreads its cells back over the control population and scDFM squeezes them into a thin sliver.

\subsubsection{Architecture ablations.}
Table~\ref{tab:arch} changes one component at a time on the held-out HepG2 cells, with three seeds per variant.
Predicting the velocity rather than the endpoint (E03) and the perturbation prior (E08) are indispensable. Without the energy loss the distributional fit worsens (E05), and without the fold-change losses concordance and discrimination drop (E07).
\texttt{WMSE} picks up differences that aggregate error misses: flow matching alone (E04) has the best energy distance of all variants but clearly lower top-DE concordance and a much higher \texttt{WMSE}, and dropping OT (E02) or shrinking the backbone (E09) also raises \texttt{WMSE} with energy unchanged. Dropping guidance (E01) mainly hurts energy distance.
Removing the hurdle head (E10, decoded from the checkpoints of Appendix Table~\ref{tab:hurdle}) leaves concordance and discrimination unchanged, since the head keeps each gene's mean, but \texttt{wilcox100} falls from $0.28$ to $0.03$ and energy distance rises, mostly because exact zeros are missing (Appendix~\ref{app:hurdle}).

\subsubsection{Perturbation-prior ablations.}
Table~\ref{tab:rep} varies the prior sources and their fusion.
The variants differ little in \texttt{ccc100} and \texttt{WMSE}, whose seed spreads overlap, but the two attention variants lead on discrimination and \texttt{wilcox100}.
Summing all four sources gives lower discrimination than xTrimoProtein alone, as the weaker sources pull the summed token toward them. Attention over the same sources beats both, and it is ahead of summation in each of nine seed-matched pairs across three pools, once only barely.
Paired tests over perturbations confirm a small \texttt{ccc100} gain for attention, at a slightly higher \texttt{WMSE} (Appendix~\ref{app:prior}).
Learned weighting is thus a safeguard against a poor choice of sources rather than a source of large gains; with the two sources of our default model, summation does as well as the best attention pool.

We also asked whether the prior helps through its biology or simply by giving each perturbation an identity. In smaller-backbone runs, an identity-only prior comes close to the biological prior, but only because every test gene was also measured in another cell line. On $362$ genes held out from all lines, the identity-only model falls to a \texttt{ccc100} of $0.22$ while the prior keeps $0.47$, and shuffling the prior across perturbations at test time removes most of the accuracy of the trained model (Appendix~\ref{app:prior}).

\begin{table}[t]
  \centering
  {\small
  \setlength{\tabcolsep}{0.6pt}
  \begin{tabular}{@{}lccccc@{}}
    \toprule
    prior & disc. & ccc & wilcox & WMSE$\downarrow$ & eng.$\downarrow$ \\
    \midrule
    r00\,ESM-2 & $.841_{{\pm}.013}$ & $.574_{{\pm}.019}$ & $.268_{{\pm}.001}$ & $4.50_{{\pm}.64}$ & $2.03_{{\pm}.06}$ \\
    r01\,ESM-C & $.837_{{\pm}.016}$ & $.561_{{\pm}.036}$ & $.261_{{\pm}.006}$ & $4.62_{{\pm}.81}$ & $2.11_{{\pm}.03}$ \\
    r02\,xTrimo & $.858_{{\pm}.005}$ & $.587_{{\pm}.021}$ & $.274_{{\pm}.002}$ & $4.36_{{\pm}.66}$ & $2.06_{{\pm}.05}$ \\
    r03\,STRING & $.844_{{\pm}.012}$ & $.571_{{\pm}.023}$ & $.264_{{\pm}.005}$ & $4.56_{{\pm}.76}$ & $2.07_{{\pm}.03}$ \\
    \midrule
    r04\,4-sum & $.852_{{\pm}.010}$ & $.589_{{\pm}.022}$ & $.272_{{\pm}.005}$ & $4.28_{{\pm}.59}$ & $2.04_{{\pm}.00}$ \\
    r05\,4-attn & $\mathbf{.869}_{{\pm}.011}$ & $.594_{{\pm}.032}$ & $.282_{{\pm}.006}$ & $4.94_{{\pm}1.1}$ & $2.09_{{\pm}.07}$ \\
    r06\,PLM-sum & $.857_{{\pm}.002}$ & $.590_{{\pm}.012}$ & $.275_{{\pm}.003}$ & $\mathbf{4.27}_{{\pm}.60}$ & $\mathbf{2.02}_{{\pm}.02}$ \\
    r07\,PLM-attn & $\mathbf{.869}_{{\pm}.010}$ & $\mathbf{.596}_{{\pm}.034}$ & $\mathbf{.283}_{{\pm}.005}$ & $4.88_{{\pm}1.2}$ & $2.06_{{\pm}.01}$ \\
    \bottomrule
  \end{tabular}}
  \caption{Perturbation-prior ablations on Replogle, mean${\pm}$std over three seeds. r00--r03 use one source; r04--r07 fuse all four sources (4) or the three PLMs (PLM) by summation or attention. xTrimo: xTrimoProtein. Columns and units as in Table~\ref{tab:arch}; \textbf{bold}: best in column.}
  \label{tab:rep}
\end{table}

\begin{figure}[tb]
  \centering
  \includegraphics[width=\columnwidth]{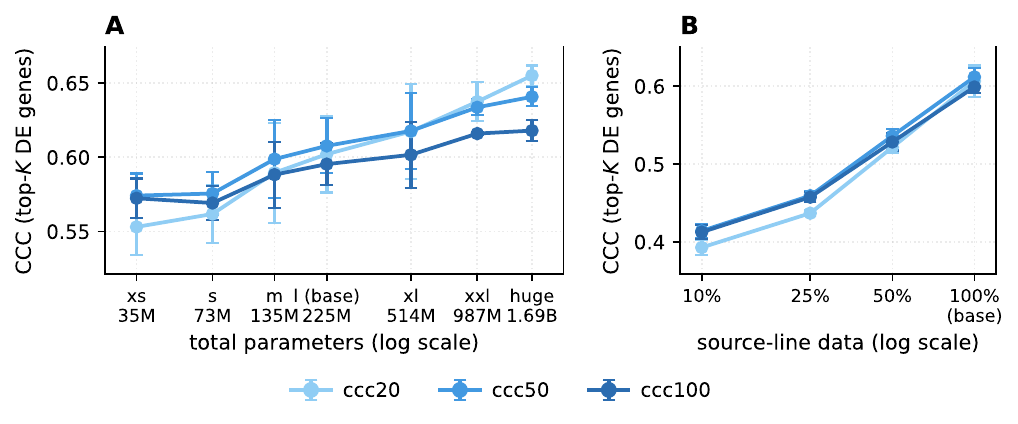}
  \caption{Scaling on Replogle (three seeds per point; error bars: seed std).
    \textbf{(A)} Model size. \textbf{(B)} Fraction of source-line training data.
    Both panels show concordance on the top-$K$ DE genes for $K{=}20,50,100$; the vertical axes differ between panels.}
  \label{fig:scale}
\end{figure}

\subsubsection{Model and data scaling.}
We scale the backbone from $35$M to $1.69$B parameters and, separately, the source-line training data from $10\%$ to $100\%$, with three seeds per setting (Figure~\ref{fig:scale}).
Model size helps only the concordance on the top-$K$ DE genes, which grows roughly linearly with the logarithm of the parameter count; the gain is largest for the top $20$ genes, smaller for the top $100$, and gone once all genes are scored, while discrimination, energy, and MSE do not move.
More data improves both concordance and discrimination, with no sign of saturation: going from half of the data to all of it adds about as much top-DE concordance as more than two decades of extra parameters.
Larger models therefore sharpen the strongest responses, but telling perturbations apart is limited by data, which is why we report the $225$M model rather than the $1.69$B one (fits in Appendix~\ref{app:scale}).

\begin{table}[t]
  \centering
  {\small
  \setlength{\tabcolsep}{4pt}
  \begin{tabular}{lccc}
    \toprule
    Model & between-var \% & cosine & within-var \% \\
    \midrule
    Ground truth & $100.0^{\dagger}$ & $.165^{\dagger}$ & $100.0^{\dagger}$ \\
    Control-mean & $29.2^{\dagger}$ & $.014^{\dagger}$ & $94.2^{\dagger}$ \\
    STATE & $36.7_{{\pm}11.6}$ & $.452_{{\pm}.060}$ & $\mathbf{94.6}_{{\pm}1.6}$ \\
    PerturbDiff & $28.1_{\pm20.6}$ & $.719_{{\pm}.200}$ & $113.3_{\pm23.9}$ \\
    scDFM & $44.0_{\pm9.4}$ & $.786_{{\pm}.110}$ & $125.6_{{\pm}17.8}$ \\
    SHIFT ($s{=}2.0$) & $177.3_{\pm9.0}$ & $.128_{{\pm}.012}$ & $117.3_{{\pm}1.2}$ \\
    SHIFT ($s{=}1.5$) & $\mathbf{126.2}_{\pm5.7}$ & $\mathbf{.188}_{{\pm}.019}$ & $115.7_{{\pm}1.3}$ \\
    \bottomrule
  \end{tabular}}
  \caption{Response collapse across perturbations. \emph{Between-var}: spread of the per-perturbation effect vectors across perturbations, as \% of the real value. \emph{Cosine}: mean pairwise cosine between the effect vectors of distinct perturbations. \emph{Within-var}: spread of cells within a condition, as \% of the real value. \textbf{Bold}: closest to the real value. Entries are mean${\pm}$std over seeds; $\dagger$ marks deterministic references.}
  \label{tab:collapse}
\end{table}

\section{Discussion}
\subsubsection{Compression keeps global structure but loses perturbation-specific signal.}
A compressed space keeps the directions that explain most of the variation across all cells, which highly expressed genes and the shared structure of the data dominate, while the response to a single perturbation often lies in a few modestly expressed genes.
Our ablation supports this. Moving the flow into $50$ PCs, with a smaller backbone for both versions, lowers concordance on the top DE genes from $0.56$ to $0.41$--$0.44$, and even the true response, projected into the same PCs, scores below SHIFT in gene space, so the loss comes from the subspace itself. A learned autoencoder latent matches gene space on \texttt{ccc100} but has a clearly higher energy distance and \texttt{WMSE} (Appendix~\ref{app:latent}). Working in gene space keeps the perturbation-specific signal that compression averages away.

\begin{figure}[t]
  \centering
  \includegraphics[width=0.75\columnwidth]{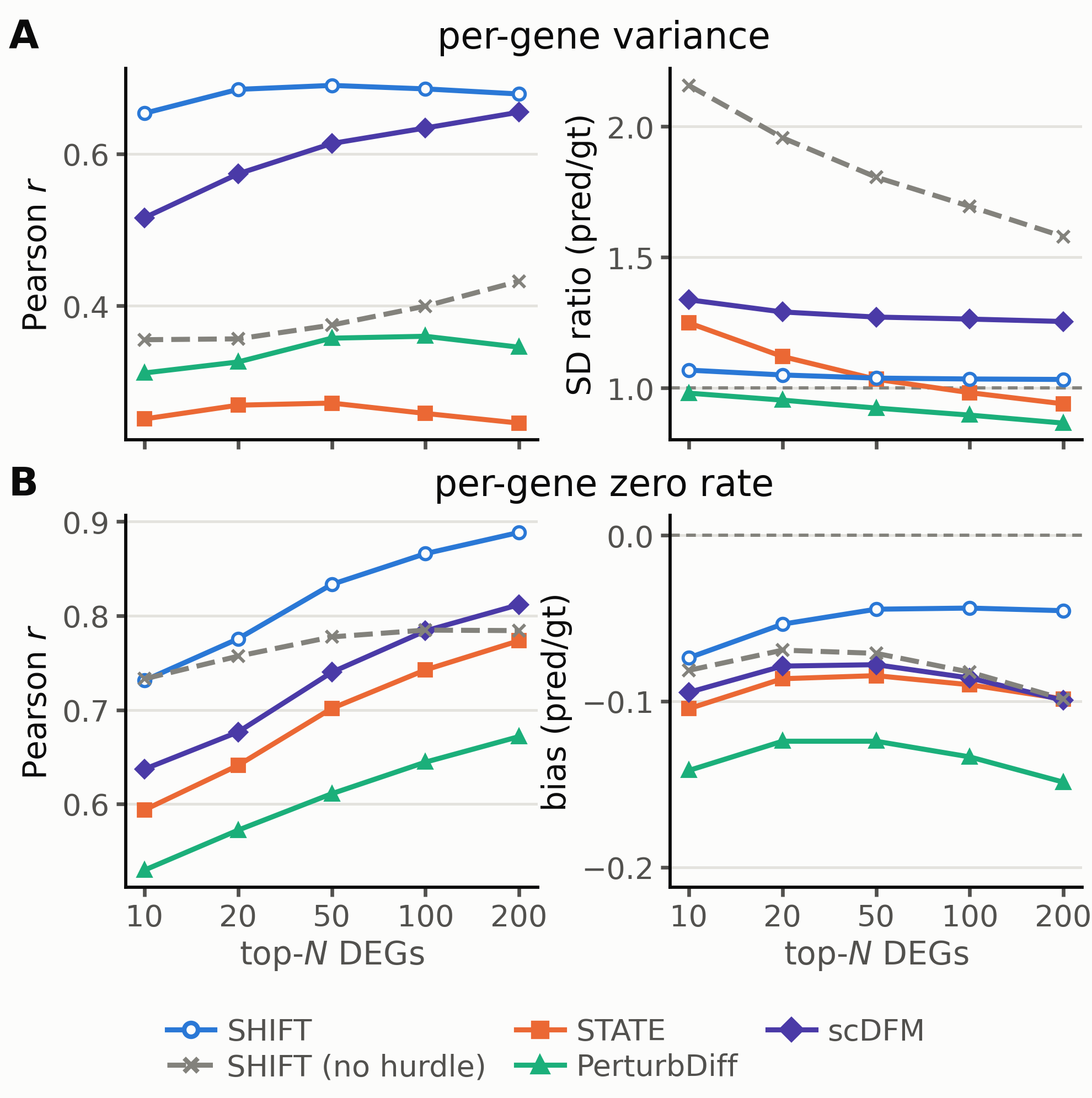}
  \caption{SHIFT best recovers the per-gene variance \textbf{(A)} and zero rate \textbf{(B)} of real cells, on the top-$N$ DE genes, averaged over test conditions. Left: correlation with the real values. Right: predicted against real (SD ratio; zero-rate difference), with the dashed line marking a perfect match. \emph{SHIFT (no hurdle)}: the same model without the hurdle head.}
  \label{fig:varzero}
\end{figure}

\subsubsection{Mean-based objectives invite collapse.}
Most current methods are trained with objectives that are lowest at the average response, which leaves an easy shortcut: predict one average effect for every perturbation.
Table~\ref{tab:collapse} checks whether models take it, and the baselines largely do. Their predicted effects differ across perturbations only about as much as those of the control-mean reference, and their effect directions are far more alike than the real ones. Within a condition their cells spread about as much as real cells, but the cloud looks nearly the same whatever gene is perturbed.
SHIFT at $s{=}1.5$ comes closest to the truth on both between-perturbation measures, while STATE is closest on the spread within a condition. Raising the guidance scale to $s{=}2.0$ overshoots the between-perturbation spread.

\subsubsection{Energy distance does not check the shape of the distribution.}
Energy distance is a proper metric, zero only when two distributions match. In $6{,}642$ dimensions, however, pairwise Euclidean distances concentrate around $(\lVert\Delta\mu\rVert^2{+}\mathrm{tr}\,\Sigma_X{+}\mathrm{tr}\,\Sigma_Y)^{1/2}$, so in practice energy distance tracks the mean shift and the total variance rather than how the variance is shared among genes.
We therefore look at what it leaves unchecked (Figure~\ref{fig:varzero}): the variance of each gene, and the fraction of cells in which each gene is zero.
SHIFT does best on both, and both get clearly worse when the hurdle head is removed. The head restores this per-gene structure while keeping the gene--gene correlation of the flow (Hurdle Recalibration, Section~\ref{sec:hurdle}), and it is why the SHIFT clouds in Figure~\ref{fig:pca} sit closer to the real ones.

\subsubsection{Limitations.}
Our Replogle evaluation is few-shot: about $30\%$ of the HepG2 perturbations are seen in training, and every test perturbation was screened in some training line, which is also why mean transfer is a strong baseline.
On fully held-out cell lines, concordance and discrimination drop substantially, although SHIFT stays above the train-mean reference and above chance (Appendix~\ref{app:xline}); we attribute this to differences between cell contexts and to the few training lines.
Results on unseen genes and unseen cytokines show that the priors carry over to new perturbations; combinatorial perturbations and new doses remain untested.

\bibliography{references}

@inproceedings{lipman2023flow,
  title={Flow Matching for Generative Modeling},
  author={Lipman, Yaron and Chen, Ricky T. Q. and Ben-Hamu, Heli and Nickel, Maximilian and Le, Matt},
  booktitle={International Conference on Learning Representations (ICLR)},
  year={2023}
}

@article{tong2024improving,
  title={Improving and Generalizing Flow-Based Generative Models with Minibatch Optimal Transport},
  author={Tong, Alexander and Fatras, Kilian and Malkin, Nikolay and Huguet, Guillaume and Zhang, Yanlei and Rector-Brooks, Jarrid and Wolf, Guy and Bengio, Yoshua},
  journal={Transactions on Machine Learning Research (TMLR)},
  year={2024}
}

@article{ho2022classifier,
  title={Classifier-Free Diffusion Guidance},
  author={Ho, Jonathan and Salimans, Tim},
  journal={arXiv preprint arXiv:2207.12598},
  year={2022}
}

@inproceedings{peebles2023scalable,
  title={Scalable Diffusion Models with Transformers},
  author={Peebles, William and Xie, Saining},
  booktitle={Proceedings of the IEEE/CVF International Conference on Computer Vision (ICCV)},
  pages={4195--4205},
  year={2023}
}

@article{szekely2013energy,
  title={Energy Statistics: A Class of Statistics Based on Distances},
  author={Sz{\'e}kely, G{\'a}bor J. and Rizzo, Maria L.},
  journal={Journal of Statistical Planning and Inference},
  volume={143},
  number={8},
  pages={1249--1272},
  year={2013}
}

@article{gretton2012kernel,
  title={A Kernel Two-Sample Test},
  author={Gretton, Arthur and Borgwardt, Karsten M. and Rasch, Malte J. and Sch{\"o}lkopf, Bernhard and Smola, Alexander},
  journal={Journal of Machine Learning Research},
  volume={13},
  pages={723--773},
  year={2012}
}

@article{lin1989concordance,
  title={A Concordance Correlation Coefficient to Evaluate Reproducibility},
  author={Lin, Lawrence I-Kuei},
  journal={Biometrics},
  volume={45},
  number={1},
  pages={255--268},
  year={1989}
}

@article{replogle2022mapping,
  title={Mapping Information-Rich Genotype-Phenotype Landscapes with Genome-Scale Perturb-seq},
  author={Replogle, Joseph M. and Saunders, Reuben A. and Pogson, Angela N. and others},
  journal={Cell},
  volume={185},
  number={14},
  pages={2559--2575},
  year={2022}
}

@article{nadig2025trade,
  title={Transcriptome-Wide Analysis of Differential Expression in Perturbation Atlases},
  author={Nadig, Ajay and Replogle, Joseph M. and Pogson, Angela N. and Murthy, Mukundh and McCarroll, Steven A. and Weissman, Jonathan S. and Robinson, Elise B. and O'Connor, Luke J.},
  journal={Nature Genetics},
  volume={57},
  number={5},
  pages={1228--1237},
  year={2025}
}

@article{zhang2025tahoe,
  title={{Tahoe-100M}: Mapping Drug-Induced Molecular Phenotypes at Single-Cell Resolution},
  author={Zhang, Jesse and Ubas, Airol A. and Svensson, Valentine and others},
  journal={Cell},
  volume={189},
  number={19},
  pages={5945--5961.e8},
  year={2026},
  doi={10.1016/j.cell.2026.08.035}
}

@article{cui2024dictionary,
  title={Dictionary of Immune Responses to Cytokines at Single-Cell Resolution},
  author={Cui, Ang and Huang, Teddy and Li, Shuqiang and Ma, Aileen and P{\'e}rez, Jorge L. and Sander, Chris and Keskin, Derin B. and Wu, Catherine J. and Fraenkel, Ernest and Hacohen, Nir},
  journal={Nature},
  volume={625},
  number={7994},
  pages={377--384},
  year={2024}
}

@article{norman2019exploring,
  title={Exploring Genetic Interaction Manifolds Constructed from Rich Single-Cell Phenotypes},
  author={Norman, Thomas M. and Horlbeck, Max A. and Replogle, Joseph M. and others},
  journal={Science},
  volume={365},
  number={6455},
  pages={786--793},
  year={2019}
}

@article{adamson2016multiplexed,
  title={A Multiplexed Single-Cell CRISPR Screening Platform Enables Systematic Dissection of the Unfolded Protein Response},
  author={Adamson, Britt and Norman, Thomas M. and Jost, Marco and others},
  journal={Cell},
  volume={167},
  number={7},
  pages={1867--1882},
  year={2016}
}

@article{lin2023evolutionary,
  title={Evolutionary-Scale Prediction of Atomic-Level Protein Structure with a Language Model},
  author={Lin, Zeming and Akin, Halil and Rao, Roshan and others},
  journal={Science},
  volume={379},
  number={6637},
  pages={1123--1130},
  year={2023}
}

@misc{esm2024cambrian,
  title={ESM Cambrian: Revealing the Mysteries of Proteins with Unsupervised Learning},
  author={{ESM Team}},
  year={2024},
  note={EvolutionaryScale, December 4, 2024. \url{https://evolutionaryscale.ai/blog/esm-cambrian}}
}

@article{chen2024xTrimoProtein,
  title={{xTrimoPGLM}: Unified 100-Billion-Parameter Pretrained Transformer for Deciphering the Language of Proteins},
  author={Chen, Bo and Cheng, Xingyi and Li, Pan and others},
  journal={Nature Methods},
  volume={22},
  number={5},
  pages={1028--1039},
  year={2025}
}

@article{szklarczyk2023string,
  title={The {STRING} Database in 2023: Protein-Protein Association Networks and Functional Enrichment Analyses for Any Sequenced Genome of Interest},
  author={Szklarczyk, Damian and Kirsch, Rebecca and Koutrouli, Mikaela and others},
  journal={Nucleic Acids Research},
  volume={51},
  number={D1},
  pages={D638--D646},
  year={2023}
}

@article{tsherniak2017defining,
  title={Defining a Cancer Dependency Map},
  author={Tsherniak, Aviad and Vazquez, Francisca and Montgomery, Phil G. and others},
  journal={Cell},
  volume={170},
  number={3},
  pages={564--576},
  year={2017}
}

@article{cui2024scgpt,
  title={{scGPT}: Toward Building a Foundation Model for Single-Cell Multi-Omics Using Generative AI},
  author={Cui, Haotian and Wang, Chloe and Maan, Hassaan and others},
  journal={Nature Methods},
  volume={21},
  number={8},
  pages={1470--1480},
  year={2024}
}

@article{lotfollahi2019scgen,
  title={{scGen} Predicts Single-Cell Perturbation Responses},
  author={Lotfollahi, Mohammad and Wolf, F. Alexander and Theis, Fabian J.},
  journal={Nature Methods},
  volume={16},
  number={8},
  pages={715--721},
  year={2019}
}

@article{lotfollahi2023predicting,
  title={Predicting Cellular Responses to Complex Perturbations in High-Throughput Screens},
  author={Lotfollahi, Mohammad and Klimovskaia Susmelj, Anna and De Donno, Carlo and others},
  journal={Molecular Systems Biology},
  volume={19},
  number={6},
  pages={e11517},
  year={2023}
}

@article{roohani2024predicting,
  title={Predicting Transcriptional Outcomes of Novel Multigene Perturbations with {GEARS}},
  author={Roohani, Yusuf and Huang, Kexin and Leskovec, Jure},
  journal={Nature Biotechnology},
  volume={42},
  number={6},
  pages={927--935},
  year={2024}
}

@article{adduri2025state,
  title={Predicting Cellular Responses to Perturbation Across Diverse Contexts with State},
  author={Adduri, Abhinav K. and Gautam, Dhruv and Bevilacqua, Beatrice and others},
  journal={Cell},
  volume={189},
  number={19},
  pages={5914--5931.e20},
  year={2026},
  doi={10.1016/j.cell.2026.07.052}
}

@inproceedings{yuan2026perturbdiff,
  title={{PerturbDiff}: Functional Diffusion for Single-Cell Perturbation Modeling},
  author={Yuan, Xinyu and Liu, Xixian and Zhang, Ya Shi and Zhang, Zuobai and Guo, Hongyu and Tang, Jian},
  booktitle={Proceedings of the 43rd International Conference on Machine Learning (ICML)},
  volume={306},
  pages={151890--151937},
  year={2026}
}

@article{jiang2026ococt,
  title={{OCOO-T}: A Simple and Scalable Virtual Cell Model for Transcriptional Perturbation Response Prediction},
  author={Jiang, Danning and Yan, Zhiwen and Wang, Qirun and An, Zheming and Zhao, Yalong and Lai, Lipeng},
  journal={arXiv preprint arXiv:2606.12838},
  year={2026}
}

@inproceedings{reddi2015decreasing,
  title={On the Decreasing Power of Kernel and Distance Based Nonparametric Hypothesis Tests in High Dimensions},
  author={Ramdas, Aaditya and Reddi, Sashank J. and P{\'o}czos, Barnab{\'a}s and Singh, Aarti and Wasserman, Larry},
  booktitle={Proceedings of the AAAI Conference on Artificial Intelligence},
  volume={29},
  number={1},
  pages={3571--3577},
  year={2015}
}

@article{vcc2026,
  title={Virtual Cell Challenge 2026: Benchmarking Zero-Shot Generalization Across Cellular Contexts},
  author={{Arc Virtual Cell Initiative Team} and Goodarzi, Hani},
  journal={Cell},
  volume={189},
  number={19},
  pages={5827--5830},
  year={2026},
  doi={10.1016/j.cell.2026.08.004}
}

@inproceedings{theis2016note,
  title={A Note on the Evaluation of Generative Models},
  author={Theis, Lucas and van den Oord, A{\"a}ron and Bethge, Matthias},
  booktitle={International Conference on Learning Representations (ICLR)},
  year={2016}
}

@inproceedings{isola2017image,
  title={Image-to-Image Translation with Conditional Adversarial Networks},
  author={Isola, Phillip and Zhu, Jun-Yan and Zhou, Tinghui and Efros, Alexei A.},
  booktitle={Proceedings of the IEEE Conference on Computer Vision and Pattern Recognition (CVPR)},
  pages={1125--1134},
  year={2017}
}

@inproceedings{ledig2017photo,
  title={Photo-Realistic Single Image Super-Resolution Using a Generative Adversarial Network},
  author={Ledig, Christian and Theis, Lucas and Husz{\'a}r, Ferenc and others},
  booktitle={Proceedings of the IEEE Conference on Computer Vision and Pattern Recognition (CVPR)},
  pages={4681--4690},
  year={2017}
}

@article{klein2025cellflow,
  title={CellFlow Enables Generative Single-Cell Phenotype Modeling with Flow Matching},
  author={Klein, Dominik and Fleck, Jonas Simon and Bobrovskiy, Daniil and others},
  journal={bioRxiv},
  note={2025.04.11.648220},
  year={2025}
}

@inproceedings{yu2026scdfm,
  title={scDFM: Distributional Flow Matching Model for Robust Single-Cell Perturbation Prediction},
  author={Yu, Chenglei and Wang, Chuanrui and Liao, Bangyan and Wu, Tailin},
  booktitle={International Conference on Learning Representations (ICLR)},
  year={2026}
}

@inproceedings{mejia2025diversity,
  title={Needles in the Haystack: Addressing Signal Dilution Improves {scRNA-seq} Perturbation Response Modeling and Evaluation},
  author={Mejia, Gabriel Mateo and Miller, Henry E. and Leblanc, Francis J. A. and Wang, Bo and Swain, Brendan and De Lima Camillo, Lucas Paulo},
  booktitle={Proceedings of the 43rd International Conference on Machine Learning (ICML)},
  volume={306},
  pages={87494--87511},
  year={2026}
}

@article{ahlmann2025deep,
  title={Deep-Learning-Based Gene Perturbation Effect Prediction Does Not Yet Outperform Simple Linear Baselines},
  author={Ahlmann-Eltze, Constantin and Huber, Wolfgang and Anders, Simon},
  journal={Nature Methods},
  volume={22},
  number={8},
  pages={1657--1661},
  year={2025}
}

@article{hao2024scfoundation,
  title={Large-Scale Foundation Model on Single-Cell Transcriptomics},
  author={Hao, Minsheng and Gong, Jing and Zeng, Xin and others},
  journal={Nature Methods},
  volume={21},
  number={8},
  pages={1481--1491},
  year={2024}
}

@article{townes2019feature,
  title={Feature Selection and Dimension Reduction for Single-Cell RNA-Seq Based on a Multinomial Model},
  author={Townes, F. William and Hicks, Stephanie C. and Aryee, Martin J. and Irizarry, Rafael A.},
  journal={Genome Biology},
  volume={20},
  pages={295},
  year={2019}
}

@inproceedings{larsen2016autoencoding,
  title={Autoencoding Beyond Pixels Using a Learned Similarity Metric},
  author={Larsen, Anders Boesen Lindbo and S{\o}nderby, S{\o}ren Kaae and Larochelle, Hugo and Winther, Ole},
  booktitle={International Conference on Machine Learning (ICML)},
  pages={1558--1566},
  year={2016}
}

@article{bunne2024how,
  title={How to Build the Virtual Cell with Artificial Intelligence: Priorities and Opportunities},
  author={Bunne, Charlotte and Roohani, Yusuf and Rosen, Yanay and others},
  journal={Cell},
  volume={187},
  number={25},
  pages={7045--7063},
  year={2024}
}

@article{rood2024toward,
  title={Toward a Foundation Model of Causal Cell and Tissue Biology with a Perturbation Cell and Tissue Atlas},
  author={Rood, Jennifer E. and Hupalowska, Anna and Regev, Aviv},
  journal={Cell},
  volume={187},
  number={17},
  pages={4520--4545},
  year={2024}
}

@article{bunne2023cellot,
  title={Learning Single-Cell Perturbation Responses Using Neural Optimal Transport},
  author={Bunne, Charlotte and Stark, Stefan G. and Gut, Gabriele and Sarabia del Castillo, Jacobo and Levesque, Mitch and Lehmann, Kjong-Van and Pelkmans, Lucas and Krause, Andreas and R{\"a}tsch, Gunnar},
  journal={Nature Methods},
  volume={20},
  number={11},
  pages={1759--1768},
  year={2023}
}

@inproceedings{chi2026departures,
  title={Departures: Distributional Transport for Single-Cell Perturbation Prediction with Neural {S}chr{\"o}dinger Bridges},
  author={Chi, Changxi and Huang, Yufei and Xia, Jun and Zheng, Jiangbin and Liu, Yunfan and Zang, Zelin and Li, Stan Z.},
  booktitle={Proceedings of the AAAI Conference on Artificial Intelligence},
  volume={40},
  number={25},
  pages={20544--20552},
  year={2026}
}

@article{dong2026stack,
  title={Stack: In-Context Learning of Single-Cell Biology},
  author={Dong, Mingze and Adduri, Abhinav and Gautam, Dhruv and others},
  journal={bioRxiv},
  note={2026.01.09.698608},
  year={2026}
}

@article{chen2026scale,
  title={{SCALE}: Scalable Conditional Atlas-Level Endpoint Transport for Virtual Cell Perturbation Prediction},
  author={Chen, Shuizhou and Yu, Lang and Lin, Xueqin and others},
  journal={bioRxiv},
  doi={10.64898/2026.03.17.712536},
  year={2026}
}

@article{finak2015mast,
  title   = {{MAST}: a flexible statistical framework for assessing transcriptional changes and characterizing heterogeneity in single-cell {RNA} sequencing data},
  author  = {Finak, Greg and McDavid, Andrew and Yajima, Masanao and Deng, Jingyuan and Gersuk, Vivian and Shalek, Alex K. and Slichter, Chloe K. and Miller, Hannah W. and McElrath, M. Juliana and Prlic, Martin and Linsley, Peter S. and Gottardo, Raphael},
  journal = {Genome Biology},
  volume  = {16},
  pages   = {278},
  year    = {2015},
  doi     = {10.1186/s13059-015-0844-5}
}

@article{lopez2018deep,
  title   = {Deep generative modeling for single-cell transcriptomics},
  author  = {Lopez, Romain and Regier, Jeffrey and Cole, Michael B. and Jordan, Michael I. and Yosef, Nir},
  journal = {Nature Methods},
  volume  = {15},
  number  = {12},
  pages   = {1053--1058},
  year    = {2018},
  doi     = {10.1038/s41592-018-0229-2}
}

\clearpage
\appendix
\renewcommand{\topfraction}{0.9}
\renewcommand{\bottomfraction}{0.8}
\renewcommand{\floatpagefraction}{0.75}
\setcounter{dbltopnumber}{3}
\renewcommand{\dbltopfraction}{0.93}
\renewcommand{\dblfloatpagefraction}{0.75}
\setcounter{figure}{0}
\setcounter{table}{0}
\renewcommand{\thefigure}{A\arabic{figure}}
\renewcommand{\thetable}{A\arabic{table}}
\setcounter{equation}{0}
\renewcommand{\theequation}{A\arabic{equation}}

\section{Notation and Implementation}
\label{app:impl}
Table~\ref{tab:notation} lists the symbols used in the main paper, and Table~\ref{tab:hparams} gives the base configuration. All hyperparameters stay fixed across ablations except the component being tested.

Some experiments were added during the review and required retraining. Training is not exactly reproducible, so a model retrained with the same configuration and seed gives slightly different numbers, and the same model can show small differences between tables. These differences stay within the seed-to-seed standard deviation and do not change any comparison or conclusion.

\subsubsection{Training and inference.}
Training has two stages. In the first, each minibatch of matched sets $(\mathcal{C}_p,\mathcal{T}_p,e_p)$ is re-paired by entropic OT (Appendix~\ref{app:ot}); we draw $t\sim\mathcal{U}[0,1]$, form $x_t$, predict the velocity and the one-step estimate $\hat{x}_1$, and minimize Eq.~\eqref{eq:total}, replacing $e_p$ by $\mathbf{0}$ with probability $0.1$.
In the second stage the flow is frozen and the hurdle head $g_\phi$ is fit with the likelihood of Eq.~\eqref{eq:hurdlenll}. Its training data are the training conditions with at least $30$ cells and the control cells of every line; no validation or test condition is used. The head predicts $\mu$ as a residual on the set mean $\bar{x}$.
At inference we integrate the guided velocity of Eq.~\eqref{eq:cfg} from the control set with $20$ Euler steps, pass the mean of the predicted cells to $g_\phi$, and recalibrate the cells as in Eq.~\eqref{eq:recal}. After the zeros are drawn, each gene's nonzero values are rescaled so that its mean returns to the mean of the flow's cells. The zeros stay at zero, so the fold change that the flow predicted is kept.

\subsubsection{Number of integration steps.}
The learned field is close to straight. Ten Euler steps give almost the same fold change as twenty, and the scores barely move between $5$ and $50$ steps (Table~\ref{tab:ode}). A single step already lands near the right cells but changes the fold change noticeably, so we use $20$ steps throughout.

\subsubsection{Optional cross-attention.}
\label{app:xattn}
Each DiT block can include a cross-attention layer that reads the encoded control set $\mathcal{C}_p$. With and without it, the model scores closely on the HepG2 split (three seeds each). The version without it (E00 in Table~\ref{tab:arch}) is slightly ahead on every metric: discrimination $0.877$ against $0.873$, \texttt{ccc100} $0.608$ against $0.595$, \texttt{wilcox100} $0.286$ against $0.281$, \texttt{WMSE} $4.40$ against $4.54$ (in units of $10^{-2}$), and energy distance $1.97$ against $2.04$.
On the three leave-cell-line-out splits, removing the layer changes the condition-level \texttt{ccc100} by $-0.002$ on K562, $+0.014$ on RPE1, and $+0.008$ on Jurkat, so the sign depends on the held-out line, and discrimination changes by at most $0.002$.
Because the flow already starts from the control cells, the layer adds little, and we keep it as an option. Rows E01--E10 of Table~\ref{tab:arch}, the Replogle comparison, and the scaling study use the model with the layer.

\begin{table}[t]
  \centering
  \footnotesize
  \setlength{\tabcolsep}{2.2pt}
  \caption{Notation.}
  \label{tab:notation}
  \begin{tabular}{llll}
    \toprule
    $G$ & number of genes & $S$ & cells per set \\
    $x_0,x_1$ & control / perturbed cell & $x_t$ & point on the path \\
    $t$ & flow time & $u_t$ & target velocity \\
    $v_\theta$ & velocity network & $e_p$ & prior token \\
    $\mathcal{C}_p,\mathcal{T}_p$ & control / perturbed set & $\hat{x}_1$ & predicted cell \\
    $\tilde{x}_1$ & recalibrated cell & $c$ & conditioning vector \\
    $\mathcal{R},R$ & prior sources, their number & $h_r$ & token of source $r$ \\
    $m_r$ & presence mask & $q$ & fusion query \\
    $H$ & attention heads & $\alpha_r^k$ & fusion weight \\
    $s$ & guidance scale & $\lambda_\bullet$ & loss weights \\
    $\pi^\star$ & OT plan & $\varepsilon$ & entropic regularization \\
    $\delta,\hat{\delta}$ & true / predicted fold change & $g_\phi$ & hurdle head \\
    $\mu,\sigma,z$ & \multicolumn{3}{l}{per-gene mean, standard deviation, zero rate} \\
    \bottomrule
  \end{tabular}
\end{table}

\begin{table}[t]
  \centering
  \footnotesize
  \caption{Euler steps at inference (seed $42$, $s{=}1.5$, $128$ cells per condition). Cosine compares the predicted fold change with the one obtained with $20$ steps.}
  \label{tab:ode}
  \setlength{\tabcolsep}{4pt}
  \begin{tabular}{lccccc}
    \toprule
    steps & cosine & \texttt{ccc100} & \texttt{discrim} & \texttt{wilcox100} & energy$\downarrow$ \\
    \midrule
    $1$ & $0.935$ & $0.600$ & $0.885$ & $0.291$ & $2.05$ \\
    $2$ & $0.972$ & $0.615$ & $0.875$ & $0.293$ & $1.85$ \\
    $5$ & $0.995$ & $0.617$ & $0.866$ & $0.290$ & $1.76$ \\
    $10$ & $0.999$ & $0.615$ & $0.863$ & $0.289$ & $1.74$ \\
    $20$ & $1$ & $0.613$ & $0.861$ & $0.287$ & $1.74$ \\
    $50$ & $1.000$ & $0.612$ & $0.860$ & $0.286$ & $1.74$ \\
    \bottomrule
  \end{tabular}
\end{table}

\begin{table}[t]
  \centering
  \scriptsize
  \setlength{\tabcolsep}{4pt}
  \caption{Base configuration.}
  \label{tab:hparams}
  \begin{tabular}{ll}
    \toprule
    Group & Setting \\
    \midrule
    Backbone & DiT, $d{=}768$, $12$ heads, $12$ layers, FFN $3072$; \\
    & ${\sim}85$M in the DiT, $225$M in the full model \\
    Sets and batches & $S{=}64$ cells per set, $32$ sets per batch \\
    Target & velocity \\
    Cross-attention & optional (Appendix~\ref{app:xattn}) \\
    OT pairing & Sinkhorn, $\varepsilon{=}0.05$, $50$ iterations \\
    Guidance & prior dropped with prob.\ $0.1$; $s\in\{1.0,1.5,2.0\}$ \\
    Prior & STRING $+$ DepMap, encoded and summed \\
    Loss weights & all $\lambda{=}1$; energy-loss blur $0.05$ \\
    Optimizer & AdamW, lr $4{\times}10^{-4}$, weight decay $0.01$, \\
    & one-cycle cosine schedule ($10\%$ warm-up), clip $1.0$ \\
    Training & $200$ epochs; seeds $42$, $43$, $44$ \\
    Sampling & Euler, $20$ steps \\
    Hurdle head & MLP, hidden size $1024$, cell-line embedding $16$, \\
    & $\log\sigma^2$ clamped to $[-8,4]$; AdamW, lr $3{\times}10^{-4}$, \\
    & weight decay $10^{-5}$, batch $1024$, $8$ epochs \\
    \bottomrule
  \end{tabular}
\end{table}

\section{Datasets and Splits}
\label{app:data}

\subsubsection{Replogle (genetic).}
Replogle is a genome-scale CRISPRi Perturb-seq screen over four cell lines. It combines the K562 genome-wide screen ($9{,}867$ targeted genes, more than $2.5$ million cells) and the RPE1 essential-gene screen of~\citet{replogle2022mapping} with the Jurkat and HepG2 essential-gene screens of~\citet{nadig2025trade}, whose processed release we use.
We hold out HepG2 and keep $30\%$ of its perturbations in training, following STATE. Every model is trained and scored on the same $6{,}642$ genes.
The test set has $945$ HepG2 perturbations. Our main tables use the $724$ of them that were observed in at least $40$ cells. Every metric we report is computed per condition against a DE list obtained from that condition's own cells, and with only a few cells this list is mostly sampling noise. The filter therefore removes noise from the reference, not hard cases from the task. It depends only on the data, so it selects the same conditions for every model, and Table~\ref{tab:celleval}, which scores all $945$ conditions, gives the same ordering.
The leave-cell-line-out splits hold out Jurkat ($854$ test conditions), K562 ($769$), and RPE1 ($793$) in the same way.
Replogle is the only screen on which we retrain every baseline ourselves. Unless a caption says otherwise, all tables and figures below use the HepG2 split with its $724$ test conditions.

\subsubsection{Tahoe-100M (small molecule).}
Tahoe-100M profiles about $100$ million cells treated with about $1{,}100$ small molecules in $50$ cancer cell lines~\cite{zhang2025tahoe}, and is released for research use. We hold out five cell lines, which gives $3{,}660$ test conditions, each a combination of drug, dose, and cell line. Models use the $2{,}000$ highly variable genes of the released baseline checkpoints.

\subsubsection{IREA (cytokine).}
IREA, the Immune Dictionary~\cite{cui2024dictionary} (GEO GSE202186, released for research use), is an \emph{in vivo} atlas of $49{,}147$ cells from $17$ mouse lymph-node immune populations, each stimulated with one of $40$ cytokines or a PBS control. We use $2{,}000$ highly variable genes and encode each cytokine with the ESM-2 embedding of its human ortholog.
We split by cytokine: $29$ cytokines for training ($402$ conditions), $4$ for validation ($57$ conditions), and $7$ unseen cytokines for testing (IFNe, IL4, IL6, IL13, IL17F, IL18, and IL20), which give $89$ test conditions across $16$ populations after the same $40$-cell filter.
SHIFT and STATE are trained from scratch on the same control cells, three seeds each. For SHIFT we use $s{=}1.0$, chosen on the validation cytokines.

\section{Metric Definitions}
\label{app:metrics}
Let $\delta$ and $\hat\delta$ be the true and predicted pseudobulk fold changes of a condition over all $G$ genes, and $\mathcal{T}_p$ and $\widehat{\mathcal{T}}_p$ the true and predicted cell sets.

\noindent\textbf{Concordance (\texttt{ccc}, \texttt{ccc}$K$).} Lin's concordance correlation coefficient~\cite{lin1989concordance} between $\hat\delta$ and $\delta$, as in Eq.~\eqref{eq:ccc}. Unlike Pearson correlation, it also drops when the predicted effect is too large or too small. \texttt{ccc}$K$ restricts both vectors to the $K$ genes with the largest true change.

\noindent\textbf{Pearson$_\delta$ and MSE.} The Pearson correlation between $\hat\delta$ and $\delta$, and the mean squared error between predicted and true mean expression.

\noindent\textbf{Energy distance.} The two-sample energy statistic~\cite{szekely2013energy} between $\widehat{\mathcal{T}}_p$ and $\mathcal{T}_p$, the same quantity as $\mathcal{L}_{\mathrm{MMD}}$ in Eq.~\eqref{eq:mmd}. It is the distance-based member of the MMD family~\cite{gretton2012kernel}.

\noindent\textbf{DE overlap (\texttt{wilcox}$K$) and direction (\texttt{dir}$K$).} We call DE genes with a Wilcoxon rank-sum test of each condition against its control, separately for the prediction and the data. \texttt{wilcox}$K$ is the fraction of the true top-$K$ DE genes that are also among the predicted top $K$, and \texttt{dir}$K$ is the fraction of the true top-$K$ genes whose predicted change has the right sign. \texttt{de\_sp100} is the Spearman correlation of the fold changes on the true top $100$.

\noindent\textbf{Discrimination (\texttt{discrim}).} For each condition we rank all predictions by their distance to the true profile and record the rank of the condition's own prediction. The average is scaled so that $0.5$ is chance and $1$ means every prediction is closest to its own target.

\noindent\textbf{\texttt{WMSE} and $R^2_w(\delta)$.} The DEG-weighted error and weighted coefficient of determination of~\citet{mejia2025diversity}. Each gene's weight comes from the DE $t$-statistic of the perturbation against all other perturbations, min--max scaled, squared, and normalized to sum to one, so the error falls on the genes that the perturbation actually moves. $R^2_w(\delta)$ uses the mean of all perturbed cells as its reference, so a prediction that ignores the perturbation scores at most $0$.

\noindent\textbf{VCC~2026 score.} The score of the Virtual Cell Challenge 2026~\cite{vcc2026}, computed with \texttt{cell-eval}~\cite{adduri2025state} (preset \texttt{vcc2026}). It averages six metrics: perturbation discrimination, expression MSE, the error of the fold changes, two measures of DE direction, and the overlap of significant DE genes. Each is rescaled so that $0$ is a generic-response baseline and $1$ is the agreement between two halves of the real cells, and none is clipped, so a model worse than the baseline scores below $0$. We compute it from log-normalized data because raw counts are not available for all models, so our values follow the challenge formula but are not official leaderboard scores.

\section{Optimal-Transport Pairing}
\label{app:ot}
Let $i,j\in\{1,\dots,S\}$ index the control and perturbed cells of a set, let $C_{ij}=\lVert x_0^{(i)}-x_1^{(j)}\rVert_2^2$, divided by its maximum, be the cost, and let $a{=}b{=}\tfrac{1}{S}\mathbf{1}$ be uniform marginals with $\mathcal{U}(a,b)=\{\pi\in\mathbb{R}^{S\times S}_{\geq0}:\pi\mathbf{1}{=}a,\ \pi^{\!\top}\mathbf{1}{=}b\}$.
The entropic OT plan is
\begin{equation}
  \pi^\star=\arg\min_{\pi\in\mathcal{U}(a,b)}\ \langle\pi,C\rangle-\varepsilon\,\mathrm{H}(\pi),
\end{equation}
where $\mathrm{H}(\pi)=-\sum_{i,j}\pi_{ij}(\log\pi_{ij}-1)$ is the entropy. We solve it with $50$ Sinkhorn iterations on $K=\exp(-C/\varepsilon)$, with $\varepsilon{=}0.05$.
Each perturbed cell $x_1^{(j)}$ is then paired with a control cell drawn from $p(i\mid j)=\pi^\star_{ij}/\sum_{i'}\pi^\star_{i'j}$, and this pair gives $x_t$ and $u_t$ in Eq.~\eqref{eq:fm}.

\section{Comparison on Replogle}
\label{app:sota}

\subsubsection{Main comparison.}
Table~\ref{tab:sota} scores all models with one evaluation script on the same $724$ conditions, averaging every trained model over three of its own seeds. SHIFT is best on nine of the eleven metrics. On the metrics that ask whether each perturbation gets its own response, its lead is far larger than the seed spread: \texttt{ccc100} is about $0.60$ against at most $0.38$ for the baselines, discrimination is above $0.87$ against at most $0.72$, and \texttt{wilcox100} is $0.28$ against at most $0.19$.
The two metrics it loses are energy distance and MSE, on which STATE is best. Both reward predictions that stay close to the average response, and the reference rows show this directly.

The three reference rows each give one fixed prediction per condition. The strongest, the \emph{perturb-mean oracle}, is given the average response of the test set itself and predicts it for every perturbation. It has a lower energy distance than SHIFT and beats scDFM on ten of the eleven metrics, yet its discrimination is at chance, because the same prediction for every perturbation cannot tell them apart. Energy, MSE, Pearson$_\delta$, and DE direction can therefore be earned largely without using the perturbation, while discrimination cannot. STATE and PerturbDiff reach a discrimination of about $0.7$, roughly halfway between the oracle and SHIFT. The \emph{train-mean} reference, which adds the average shift of the three training lines to the HepG2 controls and uses no HepG2 perturbation data, sets the floor that any model has to clear; scDFM clears it only narrowly.

The seed spread of some baselines is large. PerturbDiff's $R^2_w(\delta)$, for example, ranges from $-0.32$ to $+0.21$ across its seeds, so a single run of a baseline can be misleading. The advantage of the baselines on MSE also disappears once the error is weighted toward each perturbation's DE genes: SHIFT lowers the best baseline \texttt{WMSE} by about $40\%$ and has the highest $R^2_w(\delta)$, while scDFM is below zero for every seed, that is, worse than predicting the average response.

\begin{table*}[t]
  \centering
  \scriptsize
  \caption{Comparison on Replogle (HepG2, $724$ conditions), mean${\pm}$std over three training seeds per model (STATE and scDFM $7/42/123$, PerturbDiff $0/7/123$, SHIFT $42/43/44$). $\downarrow$: lower is better; \textbf{bold}: best among trained models. $\dagger$: one fixed prediction, so no seed. The \emph{perturb-mean oracle} predicts the average test response for every perturbation and is not a baseline.}
  \label{tab:sota}
  \setlength{\tabcolsep}{2pt}
  \begin{tabular}{lccccccccccc}
    \toprule
    Model & \texttt{ccc} & \texttt{ccc100} & \texttt{wilcox100} & energy$\downarrow$ & MSE$\downarrow$ & Pearson$_\delta$ & \texttt{discrim} & \texttt{de\_sp100} & \texttt{dir100} & \texttt{WMSE}$\downarrow$ & $R^2_w(\delta)$ \\
    \midrule
    \multicolumn{12}{l}{\emph{References that ignore the perturbation}}\\
    Control identity & $.010^{\dagger}$ & $-.003^{\dagger}$ & $.024^{\dagger}$ & $2.30^{\dagger}$ & $.0097^{\dagger}$ & $.011^{\dagger}$ & $.509^{\dagger}$ & $-.006^{\dagger}$ & $.490^{\dagger}$ & $.1056^{\dagger}$ & $-.208^{\dagger}$ \\
    Train-mean & $.104^{\dagger}$ & $.125^{\dagger}$ & $.001^{\dagger}$ & $2.47^{\dagger}$ & $.0108^{\dagger}$ & $.133^{\dagger}$ & $.510^{\dagger}$ & $.294^{\dagger}$ & $.629^{\dagger}$ & $.1027^{\dagger}$ & $-.294^{\dagger}$ \\
    Perturb-mean oracle & $.221^{\dagger}$ & $.246^{\dagger}$ & $.116^{\dagger}$ & $2.04^{\dagger}$ & $.0083^{\dagger}$ & $.262^{\dagger}$ & $.513^{\dagger}$ & $.427^{\dagger}$ & $.701^{\dagger}$ & $.0962^{\dagger}$ & $-.200^{\dagger}$ \\
    \midrule
    STATE & $.338_{\pm.052}$ & $.377_{\pm.075}$ & $.186_{\pm.015}$ & $\mathbf{1.57}_{\pm.08}$ & $\mathbf{.0052}_{\pm.0005}$ & $.387_{\pm.033}$ & $.715_{\pm.050}$ & $.506_{\pm.043}$ & $.776_{\pm.012}$ & $.0776_{\pm.0016}$ & $.159_{\pm.026}$ \\
    PerturbDiff & $.340_{\pm.090}$ & $.382_{\pm.106}$ & $.140_{\pm.069}$ & $1.72_{\pm.53}$ & $.0058_{\pm.0022}$ & $.385_{\pm.092}$ & $.675_{\pm.135}$ & $.507_{\pm.099}$ & $.771_{\pm.049}$ & $.0812_{\pm.0122}$ & $.031_{\pm.304}$ \\
    scDFM & $.169_{\pm.049}$ & $.217_{\pm.101}$ & $.086_{\pm.037}$ & $3.65_{\pm.27}$ & $.0173_{\pm.0026}$ & $.194_{\pm.057}$ & $.529_{\pm.008}$ & $.265_{\pm.111}$ & $.647_{\pm.034}$ & $.1071_{\pm.0044}$ & $-.925_{\pm.307}$ \\
    SHIFT ($s{=}2.0$) & $.359_{\pm.010}$ & $.584_{\pm.009}$ & $.270_{\pm.006}$ & $2.42_{\pm.07}$ & $.0102_{\pm.0005}$ & $.387_{\pm.009}$ & $\mathbf{.887}_{\pm.003}$ & $.548_{\pm.003}$ & $.804_{\pm.006}$ & $.0458_{\pm.0091}$ & $.068_{\pm.039}$ \\
    SHIFT ($s{=}1.5$) & $\mathbf{.388}_{\pm.007}$ & $\mathbf{.599}_{\pm.007}$ & $\mathbf{.281}_{\pm.004}$ & $2.06_{\pm.03}$ & $.0079_{\pm.0002}$ & $\mathbf{.407}_{\pm.007}$ & $.874_{\pm.004}$ & $\mathbf{.570}_{\pm.003}$ & $\mathbf{.814}_{\pm.004}$ & $\mathbf{.0447}_{\pm.0093}$ & $\mathbf{.193}_{\pm.032}$ \\
    \bottomrule
  \end{tabular}
\end{table*}

\subsubsection{Paired tests.}
The seed means above could hide a gain that comes from a few conditions. Table~\ref{tab:paired} therefore compares SHIFT with each baseline condition by condition, using the fold changes averaged over three seeds. On top-DE concordance SHIFT is ahead on $86$--$91\%$ of the $724$ conditions, with large effect sizes against all three baselines. Its \texttt{WMSE} is also lower on average against every baseline, although against STATE it wins on only about half of the conditions, so that gain comes from fewer, larger differences.
Against STATE, SHIFT is also ahead on global \texttt{ccc} ($+0.088$, $d_z{=}0.81$) and, with small effect sizes, on Pearson$_\delta$, \texttt{dir100}, and pseudobulk discrimination ($+0.025$ to $+0.029$, $d_z\le0.24$).

\begin{table}[t]
  \centering
  \scriptsize
  \caption{Paired tests over the $724$ conditions, SHIFT ($s{=}1.5$) minus baseline. CI: $95\%$ bootstrap interval. Win: share of conditions where SHIFT is better (higher \texttt{ccc100}, lower \texttt{WMSE}). $p$: Wilcoxon signed-rank test. $d_z$: paired effect size.}
  \label{tab:paired}
  \setlength{\tabcolsep}{2pt}
  \begin{tabular}{llcccc}
    \toprule
    baseline & metric & difference [CI] & win & $p$ & $d_z$ \\
    \midrule
    STATE & \texttt{ccc100} & $+0.235$ [$+0.221$, $+0.250$] & $91\%$ & $1{\times}10^{-106}$ & $1.20$ \\
    PerturbDiff & \texttt{ccc100} & $+0.196$ [$+0.182$, $+0.211$] & $86\%$ & $1{\times}10^{-87}$ & $0.97$ \\
    scDFM & \texttt{ccc100} & $+0.308$ [$+0.290$, $+0.326$] & $90\%$ & $2{\times}10^{-98}$ & $1.25$ \\
    \midrule
    STATE & \texttt{WMSE} & $-0.033$ [$-0.048$, $-0.022$] & $57\%$ & $1{\times}10^{-22}$ & $-0.18$ \\
    PerturbDiff & \texttt{WMSE} & $-0.037$ [$-0.051$, $-0.025$] & $70\%$ & $5{\times}10^{-54}$ & $-0.21$ \\
    scDFM & \texttt{WMSE} & $-0.062$ [$-0.077$, $-0.052$] & $99\%$ & $4{\times}10^{-114}$ & $-0.37$ \\
    \bottomrule
  \end{tabular}
\end{table}

\subsubsection{\texttt{cell-eval} metrics.}
Table~\ref{tab:celleval} scores all $945$ test conditions with the \texttt{cell-eval} package~\cite{adduri2025state}, three seeds per model, and gives the same picture. SHIFT leads on discrimination, clustering agreement, DE direction, and every DE metric that accounts for precision. It trails on \texttt{de\_spearman\_sig}, \texttt{pearson\_edistance}, and MAE.
scDFM has the highest DE recall, but only because it calls about eight times as many DE genes as the data contain. Its precision and ROC-AUC, the latter below chance, are the worst of the four models, which is why recall should not be read alone. PerturbDiff is again unstable across seeds: one of its three runs degenerates, which widens its spread on several metrics. Because this table includes all $945$ conditions, it also shows that the $40$-cell filter of Appendix~\ref{app:data} does not change the ordering.

\begin{table*}[t]
  \centering
  \small
  \caption{\texttt{cell-eval} metrics on all $945$ test conditions, mean${\pm}$std over three seeds per model. All predictions are scored in one run against the same real DE reference. ``Sig.\ genes called / real'' divides the number of genes a model calls DE by the true number ($451.9$ on average). Higher is better except \texttt{mae\_delta} ($\downarrow$); \textbf{bold}: best.}
  \label{tab:celleval}
  \setlength{\tabcolsep}{4pt}
  \begin{tabular}{lcccc}
    \toprule
    metric & STATE & PerturbDiff & scDFM & SHIFT \\
    \midrule
    \texttt{de\_sig\_genes\_recall} & $0.173{\pm}0.080$ & $0.245{\pm}0.118$ & $\mathbf{0.510}{\pm}0.066$ & $0.354{\pm}0.008$ \\
    \texttt{precision\_at\_N} & $0.120{\pm}0.035$ & $0.088{\pm}0.037$ & $0.059{\pm}0.005$ & $\mathbf{0.179}{\pm}0.003$ \\
    \texttt{overlap\_at\_N} & $0.134{\pm}0.036$ & $0.100{\pm}0.045$ & $0.050{\pm}0.024$ & $\mathbf{0.181}{\pm}0.003$ \\
    \texttt{pr\_auc} & $0.183{\pm}0.016$ & $0.124{\pm}0.038$ & $0.059{\pm}0.006$ & $\mathbf{0.232}{\pm}0.004$ \\
    \texttt{roc\_auc} & $0.627{\pm}0.032$ & $0.558{\pm}0.045$ & $0.453{\pm}0.036$ & $\mathbf{0.687}{\pm}0.002$ \\
    Sig.\ genes called / real & $0.88{\pm}0.55$ & $2.82{\pm}2.09$ & $8.37{\pm}0.85$ & $1.71{\pm}0.10$ \\
    \texttt{de\_direction\_match} & $0.732{\pm}0.007$ & $0.730{\pm}0.052$ & $0.614{\pm}0.039$ & $\mathbf{0.752}{\pm}0.006$ \\
    \texttt{de\_spearman\_sig} & $\mathbf{0.790}{\pm}0.012$ & $0.585{\pm}0.242$ & $0.398{\pm}0.043$ & $0.699{\pm}0.037$ \\
    \texttt{discrimination\_l2} & $0.698{\pm}0.040$ & $0.661{\pm}0.129$ & $0.526{\pm}0.009$ & $\mathbf{0.887}{\pm}0.003$ \\
    \texttt{discrimination\_cosine} & $0.636{\pm}0.019$ & $0.582{\pm}0.065$ & $0.513{\pm}0.013$ & $\mathbf{0.860}{\pm}0.009$ \\
    \texttt{clustering\_agreement} & $0.410{\pm}0.018$ & $0.304{\pm}0.250$ & $0.152{\pm}0.038$ & $\mathbf{0.502}{\pm}0.028$ \\
    \texttt{pearson\_edistance} & $\mathbf{0.806}{\pm}0.010$ & $0.578{\pm}0.418$ & $0.331{\pm}0.138$ & $0.778{\pm}0.012$ \\
    \texttt{mae\_delta} $\downarrow$ & $\mathbf{0.0501}{\pm}0.0014$ & $0.0530{\pm}0.0083$ & $0.0955{\pm}0.0055$ & $0.0752{\pm}0.0023$ \\
    \bottomrule
  \end{tabular}
\end{table*}

\section{The Hurdle Head on Every Model}
\label{app:hurdleall}
The hurdle head can decode the cells of any model, so we ask how much of SHIFT's advantage comes from the head and how much from the flow underneath it. Table~\ref{tab:hurdle_all} applies the same head to every Replogle model and scores each with and without it. We add two baselines here: CellFlow~\cite{klein2025cellflow}, trained in $100$ PCs with its official recipe over three seeds, and \emph{mean transfer}, which adds a perturbation's average shift in the other cell lines to the HepG2 control cells.
The head improves \texttt{wilcox100} for every model, because every model produces too few exact zeros. It leaves \texttt{ccc100} unchanged, because it keeps each gene's mean. Only for SHIFT, however, does it also raise the VCC~2026 score by a large margin, from at most zero to $0.55$ at $s{=}1.0$ and $0.44$ at $s{=}2.0$; for every baseline the score stays at or below $0.23$, and for some it even falls. Table~\ref{tab:vcc} breaks the score into its six members. With the head on, no member of SHIFT is negative, while every baseline is negative on at least one, most often DE-direction fidelity or the error of the fold changes. A step that keeps each gene's mean cannot repair a wrong fold change, so the head pays off only when the flow has already put the response on the right genes.

Mean transfer is a strong baseline on this split, because every test perturbation was also screened in another cell line. On pseudobulk metrics computed on the seed-$42$ predictions, it has a lower \texttt{WMSE} than SHIFT ($0.024$ against $0.040$) and a slightly higher Pearson correlation on the top $100$ genes ($0.651$ against $0.634$). SHIFT is ahead on \texttt{ccc100} ($0.595$ against $0.565$), on the DE genes with low control expression ($0.510$ against $0.456$), and on pseudobulk discrimination ($0.832$ against $0.774$). Mean transfer also needs the perturbation to have been measured in another line, and it produces one pseudobulk vector rather than a population of cells.

\begin{table}[t]
  \centering
  \scriptsize
  \caption{The same hurdle head on every Replogle model, head off\,/\,on. One run per model (CellFlow: mean of three seeds). \texttt{ccc100} does not depend on the head. $\downarrow$: lower is better; \textbf{bold}: best with the head on.}
  \label{tab:hurdle_all}
  \setlength{\tabcolsep}{2.2pt}
  \begin{tabular}{lcccc}
    \toprule
    Model & VCC~2026 & \texttt{wilcox100} & energy$\downarrow$ & \texttt{ccc100} \\
    \midrule
    SHIFT ($s{=}1.0$) & $0.00$\,/\,$\mathbf{0.55}$ & $.024$\,/\,$\mathbf{.278}$ & $2.13$\,/\,$1.87$ & $\mathbf{.599}$ \\
    SHIFT ($s{=}2.0$) & $-0.11$\,/\,$0.44$ & $.028$\,/\,$.262$ & $2.66$\,/\,$2.43$ & $.594$ \\
    SHIFT 35M ($s{=}2.0$) & $-0.14$\,/\,$0.41$ & $.028$\,/\,$.267$ & $2.57$\,/\,$2.31$ & $.561$ \\
    Mean transfer & $0.23$\,/\,$0.21$ & $.049$\,/\,$.232$ & $2.09$\,/\,$2.05$ & $.527$ \\
    STATE & $0.13$\,/\,$0.11$ & $.169$\,/\,$.241$ & $1.56$\,/\,$1.54$ & $.382$ \\
    PerturbDiff & $0.14$\,/\,$0.14$ & $.145$\,/\,$.259$ & $1.43$\,/\,$\mathbf{1.41}$ & $.404$ \\
    CellFlow & $-0.13$\,/\,$-0.25$ & $.043$\,/\,$.184$ & $9.85$\,/\,$2.42$ & $.297$ \\
    scDFM & $-0.38$\,/\,$-0.34$ & $.071$\,/\,$.154$ & $3.38$\,/\,$3.08$ & $.187$ \\
    \bottomrule
  \end{tabular}
\end{table}

\begin{table*}[t]
  \centering
  \small
  \caption{The VCC~2026 score and its six members, all with the hurdle head on (Appendix~\ref{app:metrics}). Each member is $0$ for a generic-response baseline and $1$ for the agreement between two halves of the real cells. PDS: perturbation discrimination; LFC: error of the fold changes; Dir.: DE direction; Sig.: overlap of significant DE genes. \textbf{Bold}: best.}
  \label{tab:vcc}
  \setlength{\tabcolsep}{5pt}
  \begin{tabular}{lccccccc}
    \toprule
    Model & VCC~2026 & PDS & MSE & LFC & Dir.\ fidelity & Dir.\ reach & Sig.\ Jaccard \\
    \midrule
    SHIFT ($s{=}1.0$) & $\mathbf{0.552}$ & $0.623$ & $0.321$ & $\mathbf{0.879}$ & $0.522$ & $\mathbf{0.670}$ & $0.294$ \\
    SHIFT ($s{=}2.0$) & $0.435$ & $\mathbf{0.996}$ & $0.000$ & $0.169$ & $0.578$ & $0.614$ & $0.251$ \\
    SHIFT 35M ($s{=}2.0$) & $0.407$ & $0.931$ & $0.000$ & $0.094$ & $\mathbf{0.581}$ & $0.581$ & $0.258$ \\
    Mean transfer & $0.209$ & $0.769$ & $0.000$ & $-0.141$ & $-0.118$ & $0.449$ & $0.292$ \\
    STATE & $0.111$ & $0.469$ & $0.768$ & $0.071$ & $-1.264$ & $0.376$ & $0.245$ \\
    PerturbDiff & $0.136$ & $0.359$ & $\mathbf{0.845}$ & $0.303$ & $-1.607$ & $0.470$ & $\mathbf{0.446}$ \\
    CellFlow & $-0.247$ & $0.279$ & $0.000$ & $-1.213$ & $-1.036$ & $0.244$ & $0.246$ \\
    scDFM & $-0.336$ & $0.060$ & $0.000$ & $-1.718$ & $-0.279$ & $-0.102$ & $0.023$ \\
    \bottomrule
  \end{tabular}
\end{table*}

\section{Tahoe and IREA}
\label{app:other}
On both screens every model is scored with our own pipeline, on the same test conditions and control cells, rather than quoted from published tables.

\subsubsection{Tahoe.}
On Tahoe we compare SHIFT with the checkpoint that the PerturbDiff authors trained from scratch on this dataset. Table~\ref{tab:tahoe} reports SHIFT over three seeds; Figure~\ref{fig:radar}(b) shows the seed-$42$ run. PerturbDiff is a single checkpoint, so we compare it with each SHIFT seed.
SHIFT is better on \texttt{wilcox100}, energy distance, and \texttt{WMSE} for every seed, and its lead on \texttt{wilcox100} is large. PerturbDiff is better on Pearson$_\delta$, \texttt{de\_sp100}, and \texttt{dir100} for every seed, and on \texttt{ccc100} for two of the three. The two tie on discrimination: SHIFT is ahead on average, but one of its seeds is below PerturbDiff.
Because CCC also penalizes a wrong scale, the lower \texttt{ccc100} of SHIFT could in principle come from a correct pattern predicted with the wrong amplitude. The scale-free Pearson$_\delta$, computed on the same fold changes, rules this out: PerturbDiff still leads on it, so it predicts the pattern of the strongest DE genes better, not only their size. On Tahoe, SHIFT finds the right DE genes more often and produces cell populations closer to the real ones, while PerturbDiff predicts the size and direction of the strongest changes more accurately.
Every model, the references included, has a negative $R^2_w(\delta)$ on Tahoe. Many Tahoe conditions differ only by dose and have similar responses, which makes this weighted score hard to beat, and we credit no model on it.

\begin{table*}[t]
  \centering
  \small
  \caption{Tahoe, $3{,}660$ test conditions over five held-out cell lines. SHIFT: mean${\pm}$std over seeds $42/43/44$; PerturbDiff: the authors' checkpoint trained from scratch on Tahoe; the two references ignore the perturbation. $\downarrow$: lower is better; \textbf{bold}: best among the two models.}
  \label{tab:tahoe}
  \setlength{\tabcolsep}{4pt}
  \begin{tabular}{lcccccccc}
    \toprule
    Model & \texttt{ccc100} & Pearson$_\delta$ & \texttt{wilcox100} & \texttt{de\_sp100} & \texttt{dir100} & \texttt{discrim} & energy$\downarrow$ & \texttt{WMSE}$\downarrow$ \\
    \midrule
    Control identity & $0.029$ & $0.092$ & $0.335$ & $0.082$ & $0.561$ & $0.580$ & $0.410$ & $0.0254$ \\
    Train-mean & $0.076$ & $0.198$ & $0.000$ & $0.192$ & $0.609$ & $0.586$ & $0.401$ & $0.0249$ \\
    \midrule
    PerturbDiff & $\mathbf{0.531}$ & $\mathbf{0.575}$ & $0.433$ & $\mathbf{0.584}$ & $\mathbf{0.828}$ & $0.963$ & $0.542$ & $0.0163$ \\
    SHIFT & $0.513_{\pm0.025}$ & $0.552_{\pm0.019}$ & $\mathbf{0.543}_{\pm0.011}$ & $0.551_{\pm0.032}$ & $0.803_{\pm0.012}$ & $\mathbf{0.972}_{\pm0.016}$ & $\mathbf{0.497}_{\pm0.022}$ & $\mathbf{0.0126}_{\pm0.0015}$ \\
    \bottomrule
  \end{tabular}
\end{table*}

\subsubsection{IREA.}
On the seven unseen cytokines, SHIFT is ahead of STATE on all four top-DE metrics: \texttt{ccc100} ($0.659$ against $0.598$), \texttt{de\_sp100} ($0.672$ against $0.631$), \texttt{dir100} ($0.914$ against $0.889$), and \texttt{wilcox100} ($0.244$ against $0.178$). It is also ahead on discrimination ($0.928$ against $0.904$) and \texttt{WMSE} ($0.064$ against $0.073$).
The two models tie on global \texttt{ccc} ($0.522$ against $0.523$) and MSE ($0.0154$ against $0.0153$). STATE is better on energy distance ($1.28$ against $1.34$) and on $R^2_w(\delta)$, which is negative for both ($-0.13$ against $-0.21$). All values are means over three seeds per model, and the seed standard deviations are $0.016$ or less on every top-DE metric.

\section{Guidance Scale}
\label{app:guid}
\begin{figure*}[t]
  \centering
  \includegraphics[width=\textwidth]{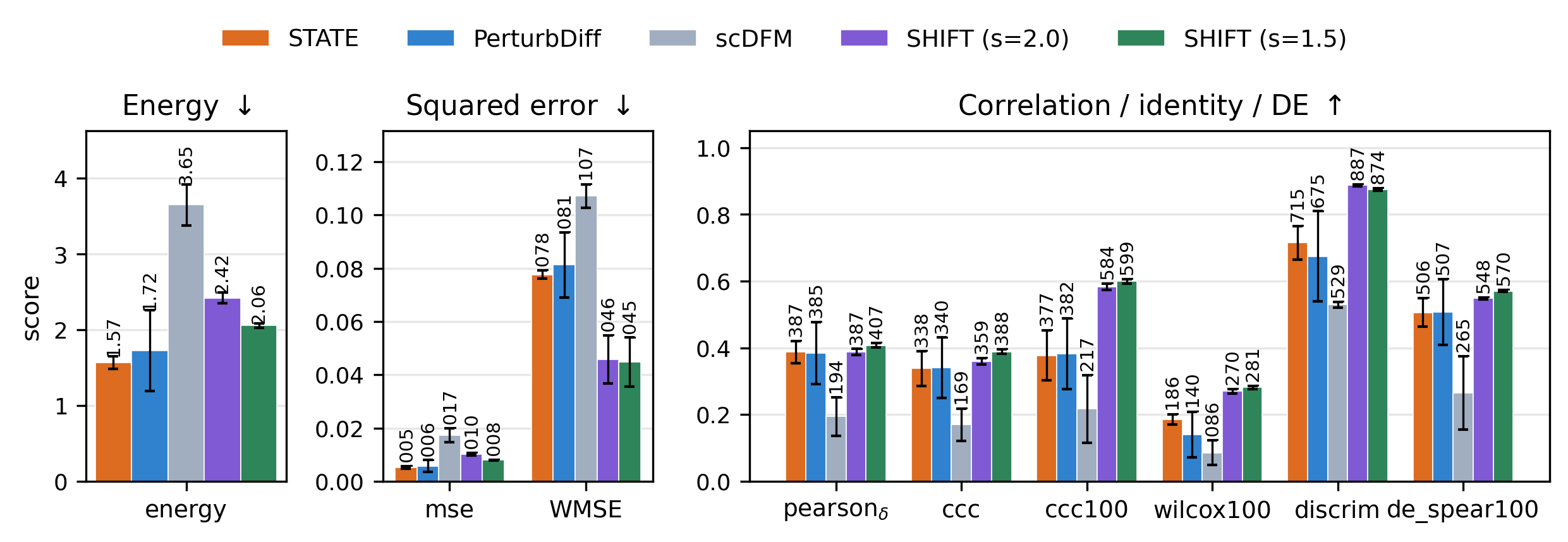}
  \caption{SHIFT at $s{=}1.5$ and $s{=}2.0$ against the three baselines, mean${\pm}$std over three seeds per model (the data of Table~\ref{tab:sota}). Lowering $s$ from $2.0$ to $1.5$ brings energy and MSE closer to the baselines and improves every correlation and DE metric, at a cost of $0.012$ in discrimination. The two squared-error panels differ: the baselines win on plain MSE, while both SHIFT settings are well ahead on the DEG-weighted \texttt{WMSE}.}
  \label{fig:cfg}
\end{figure*}

Table~\ref{tab:cfgseed} sweeps the guidance scale $s$~\cite{ho2022classifier} over three seeds. Discrimination rises steadily with $s$, and the steps between consecutive scales are larger than the seed spread. Energy distance and MSE get worse at the same time. \texttt{ccc100} peaks at $s{=}1.5$, and the other fidelity metrics change little between $s{=}1.0$ and $1.5$ before they fall.
We therefore use $s{=}1.5$: it keeps \texttt{ccc100} at its peak and discrimination high, while energy and MSE stay well below their values at $s{=}2.0$ and $3.0$. Larger scales trade fidelity for separation between perturbations, so we report $s{=}2.0$ only as the setting with higher discrimination.
Figure~\ref{fig:cfg} places $s{=}1.5$ and $s{=}2.0$ next to the three baselines. Moving from $2.0$ to $1.5$ improves every correlation and DE metric shown, at a small cost in discrimination.

\begin{table}[t]
  \centering
  \footnotesize
  \caption{Guidance sweep with the hurdle head on, mean${\pm}$std over seeds $42/43/44$. $\downarrow$: lower is better; \textbf{bold}: best.}
  \label{tab:cfgseed}
  \setlength{\tabcolsep}{1.8pt}
  \begin{tabular}{lccccc}
    \toprule
    $s$ & \texttt{ccc100} & \texttt{wilcox100} & \texttt{discrim} & \texttt{dir100} & energy$\downarrow$ \\
    \midrule
    $1.0$ & $.593_{\pm.002}$ & $\mathbf{.282}_{\pm.002}$ & $.847_{\pm.003}$ & $\mathbf{.818}_{\pm.002}$ & $\mathbf{1.89}_{\pm.02}$ \\
    $1.5$ & $\mathbf{.600}_{\pm.005}$ & $\mathbf{.282}_{\pm.004}$ & $.875_{\pm.003}$ & $.813_{\pm.004}$ & $2.05_{\pm.03}$ \\
    $2.0$ & $.584_{\pm.009}$ & $.270_{\pm.006}$ & $.887_{\pm.003}$ & $.804_{\pm.006}$ & $2.42_{\pm.07}$ \\
    $3.0$ & $.531_{\pm.012}$ & $.244_{\pm.009}$ & $\mathbf{.898}_{\pm.004}$ & $.783_{\pm.008}$ & $3.56_{\pm.19}$ \\
    \bottomrule
  \end{tabular}
\end{table}

\section{Hurdle Head}
\label{app:hurdle}

\subsubsection{The head changes zeros and spread, not the fold change.}
Table~\ref{tab:hurdle} decodes the same checkpoints with and without the head at four guidance scales. At every scale, \texttt{ccc100}, discrimination, and Pearson$_\delta$ are unchanged to within $0.0002$, because these metrics depend only on the mean of the cells, which the head keeps. What changes is \texttt{wilcox100}, which rises five- to ten-fold, and energy distance, which drops by about $0.2$. The flow therefore carries the response and the differences between perturbations, and the head adds the exact zeros that rank-based DE tests need.
Applying the head to the cells of STATE, PerturbDiff, and scDFM leaves their \texttt{ccc100}, discrimination, and \texttt{WMSE} unchanged in the same way.

\subsubsection{Training data and likelihood.}
The head is trained after the flow, and no gradient reaches the flow. At test time it reads only the mean of the predicted cells, never the true cells. On the seed-$42$ predictions, the head reaches \texttt{ccc100} $0.602$ and \texttt{wilcox100} $0.274$ (Table~\ref{tab:hurdlesteps}). A head trained only on control cells, $120$ control pseudo-conditions per line and no perturbed cells, gives the same result. The control cells alone thus carry most of what the head needs.

\subsubsection{What each step contributes.}
Table~\ref{tab:hurdlesteps} applies the steps of Eq.~\eqref{eq:recal} one at a time to the seed-$42$ cells. Rescaling the spread alone barely helps \texttt{wilcox100} and, without zeros, makes the energy distance much worse. Adding the zeros brings the zero rate from $31\%$ to $51\%$, close to the real $52\%$, and raises \texttt{wilcox100} from $0.05$ to $0.27$. The final rescaling restores the mean, which brings \texttt{ccc100} and discrimination back to their values without the head.
The table also checks the gene--gene structure. We measure the mean correlation among the top $50$ DE genes of the $100$ conditions with the strongest response. Between two random halves of the real cells this correlation is $0.589$, an upper bound for any model given the noise in half the cells. The raw flow is above it ($0.707$), because generated cells are smoother than real ones, and the full head brings it to $0.603$. If the standardized values are replaced with independent noise, the correlation drops to zero while \texttt{ccc100} does not change. The gene--gene structure therefore comes from the flow, and the head preserves it.

\begin{table}[t]
  \centering
  \footnotesize
  \caption{Hurdle head on and off across guidance scales, mean${\pm}$std over seeds $42/43/44$. Within each pair the checkpoints are the same; only the decoding differs. $\downarrow$: lower is better.}
  \label{tab:hurdle}
  \setlength{\tabcolsep}{1.0pt}
  \begin{tabular}{llccccc}
    \toprule
    $s$ & head & \texttt{ccc100} & \texttt{wilcox100} & \texttt{discrim} & Pearson$_\delta$ & energy$\downarrow$ \\
    \midrule
    \multirow{2}{*}{$1.0$} & on & $.593_{\pm.002}$ & $.282_{\pm.002}$ & $.847_{\pm.003}$ & $.420_{\pm.007}$ & $1.89_{\pm.02}$ \\
    & off & $.593_{\pm.002}$ & $.029_{\pm.002}$ & $.847_{\pm.003}$ & $.420_{\pm.007}$ & $2.13_{\pm.02}$ \\
    \multirow{2}{*}{$1.5$} & on & $.600_{\pm.005}$ & $.282_{\pm.004}$ & $.875_{\pm.003}$ & $.408_{\pm.008}$ & $2.05_{\pm.03}$ \\
    & off & $.600_{\pm.005}$ & $.030_{\pm.003}$ & $.875_{\pm.003}$ & $.408_{\pm.008}$ & $2.28_{\pm.02}$ \\
    \multirow{2}{*}{$2.0$} & on & $.584_{\pm.009}$ & $.270_{\pm.006}$ & $.887_{\pm.003}$ & $.387_{\pm.009}$ & $2.42_{\pm.07}$ \\
    & off & $.584_{\pm.009}$ & $.035_{\pm.006}$ & $.887_{\pm.003}$ & $.387_{\pm.009}$ & $2.63_{\pm.06}$ \\
    \multirow{2}{*}{$3.0$} & on & $.531_{\pm.012}$ & $.244_{\pm.009}$ & $.898_{\pm.004}$ & $.347_{\pm.012}$ & $3.56_{\pm.19}$ \\
    & off & $.531_{\pm.012}$ & $.049_{\pm.010}$ & $.898_{\pm.004}$ & $.347_{\pm.012}$ & $3.77_{\pm.18}$ \\
    \bottomrule
  \end{tabular}
\end{table}

\begin{table}[t]
  \centering
  \scriptsize
  \caption{The steps of the hurdle head, applied one at a time (seed $42$, $s{=}1.5$). The last row replaces the standardized values with independent noise. Gene--gene $r$: mean correlation among the top $50$ DE genes of the $100$ strongest conditions; between two halves of the real cells it is $0.589$. Real cells have $52\%$ zeros. $\downarrow$: lower is better.}
  \label{tab:hurdlesteps}
  \setlength{\tabcolsep}{1.5pt}
  \begin{tabular}{lccccc}
    \toprule
    decoding & \texttt{ccc100} & \texttt{wilcox100} & energy$\downarrow$ & zeros & gene--gene $r$ \\
    \midrule
    flow only (head off) & $0.602$ & $0.028$ & $2.33$ & $31\%$ & $0.707$ \\
    $+$ rescale spread & $0.602$ & $0.050$ & $4.94$ & $0\%$ & $0.707$ \\
    $+$ zeros & $0.588$ & $0.273$ & $1.96$ & $51\%$ & $0.603$ \\
    $+$ restore mean (full) & $0.602$ & $0.274$ & $2.07$ & $51\%$ & $0.603$ \\
    \midrule
    independent noise & $0.602$ & $0.272$ & $2.09$ & $51\%$ & $-0.002$ \\
    \bottomrule
  \end{tabular}
\end{table}

\section{Perturbation Priors}
\label{app:prior}

\subsubsection{Sources.}
Every prior is a frozen vector per perturbed gene, $z$-scored per column, and no source is fine-tuned. Three are protein language-model embeddings of the gene product: ESM-2~\cite{lin2023evolutionary}, ESM Cambrian (ESM-C)~\cite{esm2024cambrian}, and xTrimoProtein~\cite{chen2024xTrimoProtein}. STRING~\cite{szklarczyk2023string} gives a graph embedding of the protein-interaction neighborhood, and the Cancer Dependency Map (DepMap)~\cite{tsherniak2017defining} a profile of co-dependencies across cancer cell lines. All arms in Tables~\ref{tab:rep} and~\ref{tab:priorfuse} use seeds $42$, $43$, and $44$.

\subsubsection{Summation against attention.}
In Table~\ref{tab:rep}, attention and summation are close on \texttt{ccc100} and \texttt{WMSE}, but attention leads on discrimination. The clearest sign of what attention adds is that summation falls below its own best member: summing all four sources (r04) gives a lower discrimination than xTrimoProtein alone (r02), because the weaker sources, ESM-C and STRING, pull the summed token toward them. Attention over the same four sources (r05) beats both, so the gain comes from choosing which source to trust for each perturbation, not from having more sources.
Because the two fusions share seeds, we also compare them seed by seed. Attention has the higher discrimination in all nine seed-matched pairs across three pools (Table~\ref{tab:priorpaired}), though in one pair the margin is only $0.0005$. Paired tests over conditions agree on \texttt{ccc100} and on DE genes with low control expression, where attention gains $0.009$ to $0.016$ in each pool, but they also show that attention has a slightly higher \texttt{WMSE} in every pool. Pseudobulk discrimination does not differ. Attention is therefore not better on every metric, and we see it as a safeguard against a poor choice of sources rather than as a source of large gains.

\begin{table}[t]
  \centering
  \scriptsize
  \caption{Attention minus summation in three pools. \texttt{ccc100}, concordance on low-expression DE genes, and \texttt{WMSE}: mean paired difference over $724$ conditions (three-seed means); all are significant (Wilcoxon $p\le7{\times}10^{-5}$), and a positive \texttt{WMSE} means attention is worse. Last column: difference in discrimination for seeds $42/43/44$. The 4-source and 3-PLM pools are from Table~\ref{tab:rep}, the 5-source pool from Table~\ref{tab:priorfuse}.}
  \label{tab:priorpaired}
  \setlength{\tabcolsep}{1.5pt}
  \begin{tabular}{lcccc}
    \toprule
    pool & \texttt{ccc100} & low-expr.\ DEG & \texttt{WMSE} & \texttt{discrim}, per seed \\
    \midrule
    4-source & $+0.009$ & $+0.016$ & $+0.005$ & $+.022/{+}.014/{+}.016$ \\
    3-PLM & $+0.012$ & $+0.015$ & $+0.004$ & $+.019/{+}.0005/{+}.018$ \\
    5-source & $+0.009$ & $+0.013$ & $+0.003$ & $+.007/{+}.009/{+}.011$ \\
    \bottomrule
  \end{tabular}
\end{table}

\subsubsection{Adding a functional prior.}
Table~\ref{tab:priorfuse} adds DepMap to the four-source pool. Attention again beats summation with five sources ($0.880$ against $0.872$ in discrimination).
STRING and DepMap alone, summed (f1), match the best five-source pool within seed noise in discrimination and \texttt{ccc100}, at a fraction of the encoder cost. This is the prior of our default model, so the main results do not depend on a large pool of sources. On this benchmark, network and dependency structure are as informative as any pool with protein language models that we tried.

\begin{table}[t]
  \centering
  \scriptsize
  \caption{Prior pools with and without DepMap, mean${\pm}$std over seeds $42/43/44$. 4-source: ESM-2, ESM-C, xTrimoProtein, and STRING. f2 and f3 are r04 and r05 of Table~\ref{tab:rep}. $\downarrow$: lower is better; \textbf{bold}: best.}
  \label{tab:priorfuse}
  \setlength{\tabcolsep}{1.5pt}
  \begin{tabular}{llcccc}
    \toprule
    ID & sources / fusion & \texttt{ccc100} & \texttt{discrim} & \texttt{dir100} & energy$\downarrow$ \\
    \midrule
    f1 & STRING$+$DepMap, sum & $\mathbf{.617}_{\pm.015}$ & $\mathbf{.882}_{\pm.003}$ & $\mathbf{.819}_{\pm.002}$ & $2.00_{\pm.07}$ \\
    f2 & 4-source, sum & $.589_{\pm.022}$ & $.852_{\pm.010}$ & $.806_{\pm.006}$ & $2.04_{\pm.00}$ \\
    f3 & 4-source, attn. & $.594_{\pm.032}$ & $.869_{\pm.011}$ & $.811_{\pm.008}$ & $2.09_{\pm.07}$ \\
    f4 & 4-source$+$DepMap, sum & $.607_{\pm.007}$ & $.872_{\pm.002}$ & $.814_{\pm.002}$ & $\mathbf{1.98}_{\pm.02}$ \\
    f5 & 4-source$+$DepMap, attn. & $.611_{\pm.015}$ & $.880_{\pm.003}$ & $\mathbf{.819}_{\pm.004}$ & $2.02_{\pm.03}$ \\
    \bottomrule
  \end{tabular}
\end{table}

\subsubsection{Biology or identity?}
\label{app:priorid}
Removing the prior altogether (E08 in Table~\ref{tab:arch}) leaves the model with no way to tell perturbations apart. A prior could help, however, simply by giving each perturbation a distinct identity. Table~\ref{tab:priorid} separates the two.
The upper part changes the prior of the trained model at test time. Shuffling the prior vectors across perturbations, replacing them with random orthogonal vectors, or setting them to zero all bring discrimination down to chance, so the trained model relies on the prior it was given.
The lower part retrains the model with a smaller backbone ($d{=}512$, $6$ layers, $40$ epochs), so it should be compared only within itself. An identity-only prior, a shuffled prior that gives each gene the same arbitrary vector in every cell line, comes close to the biological prior on the standard split. This works because every test gene was also measured in another line, so the model can look up its response there. When $362$ test genes are held out from all cell lines, the identity-only prior falls to chance discrimination, while the biological prior keeps most of its accuracy. The prior therefore helps through its biology, not only as an identity.

\begin{table}[t]
  \centering
  \scriptsize
  \caption{Biological prior against identity-only priors. Top: the trained SHIFT (seed $42$) with its prior replaced at test time. Bottom: models retrained with a smaller backbone; ``unseen'' holds out $362$ test genes from every cell line.}
  \label{tab:priorid}
  \setlength{\tabcolsep}{2pt}
  \begin{tabular}{lccc}
    \toprule
    prior & test genes & \texttt{ccc100} & \texttt{discrim} \\
    \midrule
    \multicolumn{4}{l}{\emph{Trained SHIFT, prior replaced at test time}}\\
    STRING$+$DepMap (as trained) & $724$ & $0.601$ & $0.863$ \\
    shuffled across perturbations & $724$ & $0.161$ & $0.516$ \\
    random orthogonal & $724$ & $0.192$ & $0.507$ \\
    zero & $724$ & $0.072$ & $0.505$ \\
    \midrule
    \multicolumn{4}{l}{\emph{Retrained, smaller backbone}}\\
    biological prior & $724$ & $0.559$ & $0.845$ \\
    identity only (shared across lines) & $724$ & $0.518$ & $0.793$ \\
    biological prior, unseen genes & $362$ & $0.466$ & $0.749$ \\
    identity only, unseen genes & $362$ & $0.222$ & $0.506$ \\
    \bottomrule
  \end{tabular}
\end{table}

\section{Gene Space versus Compressed Spaces}
\label{app:latent}
Table~\ref{tab:latent} compares the flow in gene space with flows in two kinds of compressed space.
For PCA we follow CellFlow and take the top $50$ PCs of single-cell expression, computed on $200{,}000$ training cells without any test perturbation; they explain $20\%$ of the single-cell variance. Both the gene-space and the PCA models use a smaller backbone ($d{=}512$, $6$ layers) with the full SHIFT recipe, and the PCA models even train longer ($60$ against $40$ epochs). In PCA, top-DE concordance falls from $0.56$ to $0.41$--$0.44$ and \texttt{WMSE} rises from $0.072$ to $0.075$--$0.077$. The bound for any model in this space is the true response projected onto the same $50$ PCs, and even this bound ($0.573$) scores below SHIFT in gene space ($0.599$). The loss therefore comes from the subspace itself, not from training. The PCA models do reach a lower energy distance, which fits our point that energy distance tracks the global structure that PCA keeps.
For learned latents we train an autoencoder and run the flow in its latent space, at widths from $32$ to $1024$, three seeds each. From width $256$ up, \texttt{ccc100} matches gene space, and the latents are even slightly better on DE genes with low control expression. They pay elsewhere: \texttt{WMSE} is at least $0.070$ against $0.046$ for gene space on the same scorer, energy distance is at least $2.88$ against $2.06$ at every width, and pseudobulk discrimination is lower ($0.73$--$0.81$ against $0.83$). A learned latent thus keeps the ranking of the top DE genes but loses the calibration of each perturbation's response.

\begin{table}[t]
  \centering
  \scriptsize
  \caption{Gene space against compressed spaces on Replogle. The hurdle head is applied in every row. Rows marked with the same symbol share a backbone and are comparable. PCA rows: seeds $42/43/44$; the oracle projects the true fold change onto the same $50$ PCs.}
  \label{tab:latent}
  \setlength{\tabcolsep}{2.5pt}
  \begin{tabular}{lccc}
    \toprule
    space & \texttt{ccc100} & \texttt{WMSE}$\downarrow$ & energy$\downarrow$ \\
    \midrule
    gene space, SHIFT (three seeds) & $0.599$ & $0.046$ & $2.06$ \\
    latent, width $256$ (three seeds) & $0.593$ & $0.072$ & $2.98$ \\
    latent, width $512$ (three seeds) & $0.601$ & $0.070$ & $2.99$ \\
    \midrule
    gene space, small backbone$^{\ast}$ & $0.559$ & $0.072$ & $2.11$ \\
    $50$ PCs, small backbone$^{\ast}$ & $0.41$--$0.44$ & $0.075$--$0.077$ & $1.55$--$1.57$ \\
    $50$ PCs, true response (oracle) & $0.573$ & $0.068$ & -- \\
    \bottomrule
  \end{tabular}
\end{table}

\section{Model and Data Scaling}
\label{app:scale}
With the training recipe fixed, we vary the size of the DiT backbone from $35$M to $1.69$B total parameters, and separately the fraction of source-line training data from $10\%$ to $100\%$, three seeds per setting (Table~\ref{tab:scale}).

\subsubsection{Model size helps only the strongest DE genes.}
\begin{figure*}[!t]
  \centering
  \includegraphics[width=0.72\textwidth]{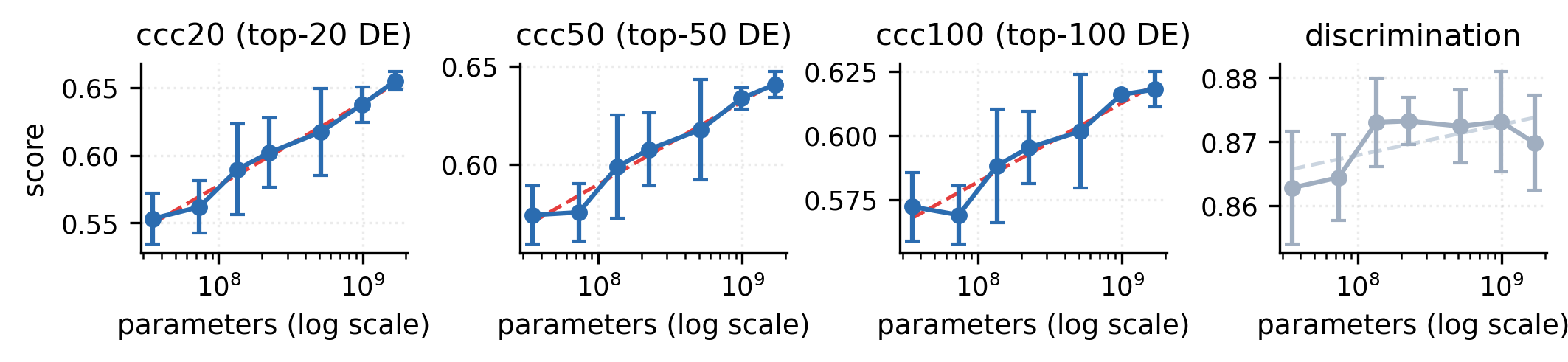}
  \caption{Concordance on the top-$K$ DE genes against model size ($35$M to $1.69$B total parameters, seven sizes, three seeds each; error bars: seed std; dashed lines: fits against $\log_{10}$ of the parameter count). The slope shrinks as $K$ grows from $20$ to $100$ and is zero for discrimination.}
  \label{fig:scaletopk}
\end{figure*}

\begin{figure*}[!t]
  \centering
  \includegraphics[width=0.78\textwidth]{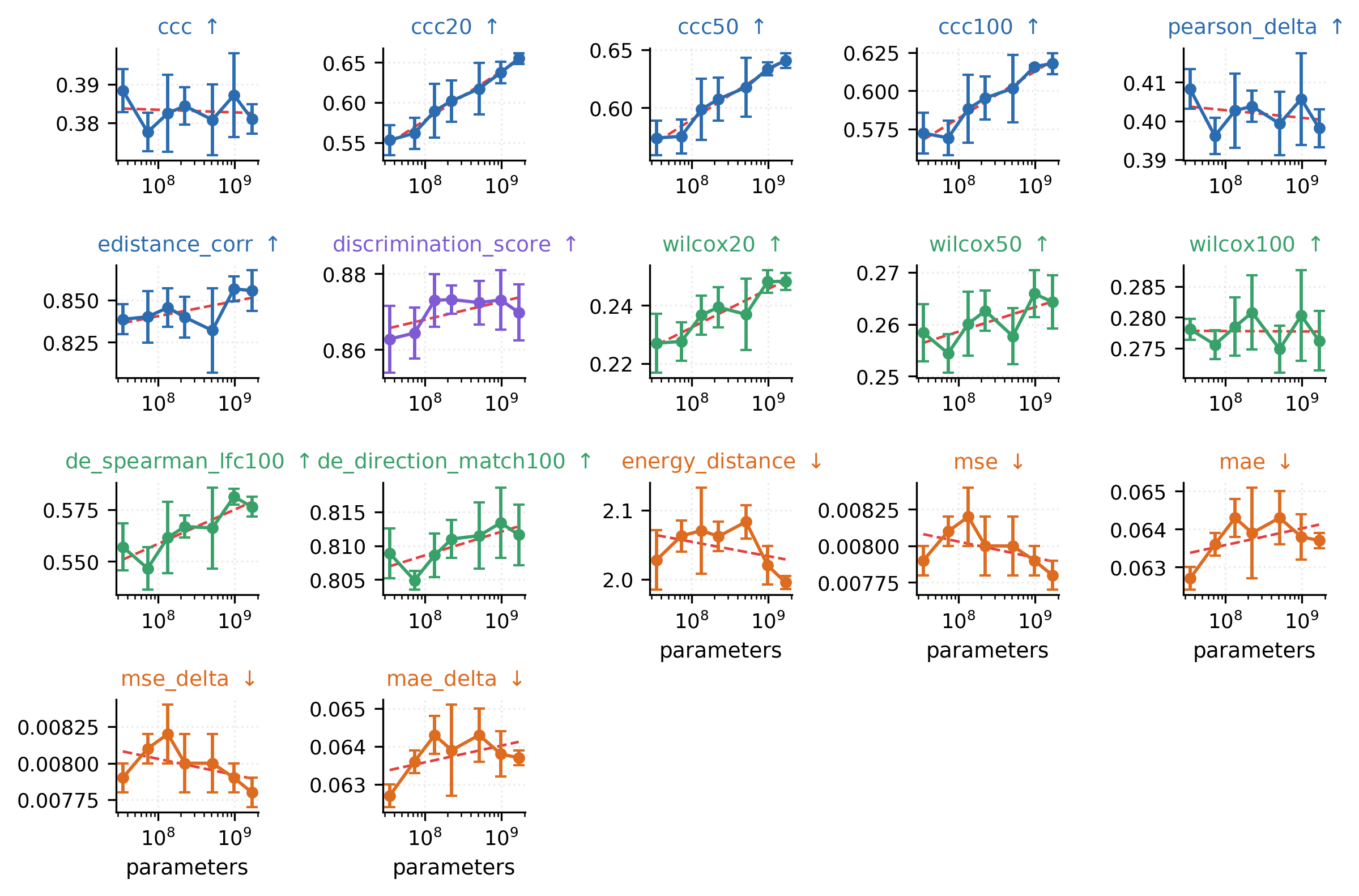}
  \caption{Every metric against model size (seven sizes, three seeds each). Only the metrics restricted to the top DE genes (\texttt{ccc20}, \texttt{ccc50}, \texttt{ccc100}, \texttt{wilcox20}, and \texttt{de\_spearman\_lfc100}) reach $R^2{>}0.6$ against $\log_{10}$ of the parameter count. Whole-profile correlations, discrimination, and all distances stay flat within seed noise. \texttt{mae} and \texttt{mae\_delta}, and likewise \texttt{mse} and \texttt{mse\_delta}, coincide because the shared control mean cancels.}
  \label{fig:scaleall}
\end{figure*}

Model size does not move discrimination: it stays near $0.87$ from $135$M to $1.69$B parameters, and the fitted slope ($+0.005$ per tenfold increase, $R^2{=}0.43$) is within seed noise. Energy distance, MSE, and MAE do not move either (Figure~\ref{fig:scaleall}).
What grows is the concordance on the top-$K$ DE genes, and it grows roughly linearly with the logarithm of the parameter count (Figure~\ref{fig:scaletopk}). The slope is largest for the top $20$ genes ($+0.061$ per tenfold increase, $R^2{=}0.99$), smaller for the top $50$ ($+0.042$) and top $100$ ($+0.031$), and zero once all $6{,}642$ genes are scored. The rank-based DE overlap shows the same pattern: \texttt{wilcox20} grows, \texttt{wilcox50} barely, and \texttt{wilcox100} not at all. Two unrelated families of metrics agree, so the pattern is unlikely to be an artifact. Extra capacity is spent on the few genes that respond most strongly, not on the whole profile and not on telling perturbations apart. A linear fit against the parameter count is clearly worse than the logarithmic fit ($R^2{=}0.76$ against $0.94$ for \texttt{ccc100}), so each tenfold increase buys a roughly constant gain.

\subsubsection{Data is the limiting factor.}
More data improves both concordance and discrimination, with no sign of saturation at $100\%$. With $10\%$ of the source-line data, discrimination falls from $0.88$ to $0.73$ and \texttt{ccc100} from $0.60$ to $0.41$. Going from half of the data to all of it adds about $0.07$ to \texttt{ccc100} and $0.04$ to discrimination; reaching the same gain in \texttt{ccc100} through model size would take more than a hundredfold increase in parameters, and discrimination would still not move.
The gains available to SHIFT are therefore limited by data, not by capacity. This is why we report the $225$M model rather than the $1.69$B one; the $135$M model already matches it on discrimination. Broader perturbation coverage and better priors are likely to matter more than larger networks.

\begin{table}[t]
  \centering
  \scriptsize
  \caption{Model size and data volume, mean${\pm}$std over seeds $42/43/44$, $s{=}1.5$. Model scaling changes only the DiT backbone; data scaling changes only the fraction of source-line training data, with the same test conditions. Parameters count the whole model at $G{=}6{,}642$. $\downarrow$: lower is better; \textbf{bold}: best.}
  \label{tab:scale}
  \setlength{\tabcolsep}{1.5pt}
  \begin{tabular}{lccccc}
    \toprule
    setting & \texttt{ccc20} & \texttt{ccc50} & \texttt{ccc100} & \texttt{discrim} & energy$\downarrow$ \\
    \midrule
    \multicolumn{6}{l}{\emph{Model size (total parameters)}}\\
    xs ($35$M) & $.553_{\pm.019}$ & $.574_{\pm.015}$ & $.572_{\pm.013}$ & $.863_{\pm.009}$ & $2.03_{\pm.04}$ \\
    s ($73$M) & $.562_{\pm.019}$ & $.576_{\pm.015}$ & $.569_{\pm.011}$ & $.864_{\pm.007}$ & $2.06_{\pm.02}$ \\
    m ($135$M) & $.590_{\pm.034}$ & $.599_{\pm.026}$ & $.588_{\pm.022}$ & $\mathbf{.873}_{\pm.007}$ & $2.07_{\pm.06}$ \\
    l ($225$M, default) & $.602_{\pm.026}$ & $.608_{\pm.018}$ & $.595_{\pm.014}$ & $\mathbf{.873}_{\pm.004}$ & $2.06_{\pm.02}$ \\
    xl ($514$M) & $.617_{\pm.032}$ & $.618_{\pm.025}$ & $.602_{\pm.022}$ & $.872_{\pm.006}$ & $2.08_{\pm.02}$ \\
    xxl ($987$M) & $.637_{\pm.013}$ & $.634_{\pm.005}$ & $.616_{\pm.001}$ & $\mathbf{.873}_{\pm.008}$ & $2.02_{\pm.03}$ \\
    huge ($1.69$B) & $\mathbf{.655}_{\pm.007}$ & $\mathbf{.641}_{\pm.006}$ & $\mathbf{.618}_{\pm.007}$ & $.870_{\pm.007}$ & $\mathbf{2.00}_{\pm.01}$ \\
    \midrule
    \multicolumn{6}{l}{\emph{Source-line training data}}\\
    $10\%$ & $.393_{\pm.010}$ & $.414_{\pm.009}$ & $.412_{\pm.009}$ & $.733_{\pm.007}$ & $2.21_{\pm.04}$ \\
    $25\%$ & $.437_{\pm.004}$ & $.459_{\pm.006}$ & $.457_{\pm.006}$ & $.777_{\pm.004}$ & $2.15_{\pm.02}$ \\
    $50\%$ & $.521_{\pm.007}$ & $.536_{\pm.009}$ & $.528_{\pm.011}$ & $.833_{\pm.008}$ & $2.11_{\pm.03}$ \\
    $100\%$ (default) & $\mathbf{.607}_{\pm.020}$ & $\mathbf{.612}_{\pm.012}$ & $\mathbf{.599}_{\pm.007}$ & $\mathbf{.875}_{\pm.004}$ & $\mathbf{2.06}_{\pm.03}$ \\
    \bottomrule
  \end{tabular}
\end{table}

\section{Leave-Cell-Line-Out Transfer}
\label{app:xline}
To test transfer to a cell line with no perturbation data at all, we train on three lines and evaluate on the fourth, holding out Jurkat, K562, and RPE1 in turn (Table~\ref{tab:xline}). Each split uses the same configuration, seeds, and scoring as the main HepG2 result, which the table repeats in its first row.
This setting is much harder than the few-shot HepG2 split. \texttt{ccc100} falls from $0.60$ to $0.18$--$0.31$, discrimination from $0.88$ to $0.63$--$0.70$, and the energy distance grows several-fold, since none of the target line's perturbed cells is seen in training. SHIFT still stays above chance discrimination ($0.50$) on all three lines and gets the direction of most top DE genes right ($65$--$68\%$). For reference, the train-mean anchor of the HepG2 split, which likewise uses no perturbation data from the target line, reaches only $0.125$ in \texttt{ccc100} and $0.510$ in discrimination. The drop is in line with the data-scaling results above, where cutting the source-line data to $10\%$ lowers \texttt{ccc100} from $0.60$ to $0.41$.

\begin{table}[t]
  \centering
  \scriptsize
  \caption{Leave-cell-line-out transfer, mean${\pm}$std over seeds $42/43/44$. Each row trains on the other lines and tests on the named line. The HepG2 row is the main few-shot result. Each line has its own split, so the rows show the cost of a new context rather than a ranking of lines. $\downarrow$: lower is better.}
  \label{tab:xline}
  \setlength{\tabcolsep}{0.8pt}
  \begin{tabular}{lcccccc}
    \toprule
    target & $n$ & \texttt{ccc100} & \texttt{wilcox100} & \texttt{discrim} & \texttt{dir100} & energy$\downarrow$ \\
    \midrule
    HepG2 (main) & $724$ & $.599_{\pm.007}$ & $.281_{\pm.004}$ & $.875_{\pm.004}$ & $.814_{\pm.004}$ & $2.06_{\pm.03}$ \\
    \midrule
    Jurkat & $854$ & $.183_{\pm.035}$ & $.114_{\pm.008}$ & $.633_{\pm.047}$ & $.653_{\pm.013}$ & $11.11_{\pm.24}$ \\
    K562 & $769$ & $.243_{\pm.006}$ & $.126_{\pm.004}$ & $.658_{\pm.007}$ & $.674_{\pm.005}$ & $10.22_{\pm.20}$ \\
    RPE1 & $793$ & $.309_{\pm.017}$ & $.137_{\pm.009}$ & $.698_{\pm.061}$ & $.684_{\pm.011}$ & $9.01_{\pm.20}$ \\
    \bottomrule
  \end{tabular}
\end{table}

\section{Design Comparison}
\label{app:design}
Table~\ref{tab:design} compares SHIFT with six distribution-level models along four axes: the space the model works in, how it generates cells and from what starting point, how it uses the control cells, and how it encodes the perturbation.
The models differ on every axis. CellFlow and PerturbDiff work in a compressed space (PCs or a kernel embedding), while scDFM, Departures, and SHIFT work on the measured genes. CellOT, Departures, CellFlow, and SHIFT transport control cells to perturbed cells, while scDFM and PerturbDiff generate from noise. The control cells enter as anything from a single pooled embedding to a full set. SHIFT is the only one that combines control-to-perturbed transport in gene space with losses on each perturbation's fold change, a prior fused from several sources, and a separate head for zeros and per-gene spread.

\begin{table*}[t]
  \centering
  \footnotesize
  \caption{Design of SHIFT and recent distribution-level perturbation models. ``$-$'': no such component.}
  \label{tab:design}
  \setlength{\tabcolsep}{2.5pt}
  \begin{tabular}{p{2.7cm}p{1.9cm}p{3.3cm}p{2.6cm}p{2.5cm}p{1.6cm}}
    \toprule
    Model & Space & Generation & Control cells & Perturbation prior & Zeros \\
    \midrule
    CellOT~\cite{bunne2023cellot} & genes or PCs & neural OT map, control$\to$perturbed & source of the map & one model per perturbation & $-$ \\
    Departures~\cite{chi2026departures} & genes & Schr\"odinger bridge, control$\to$perturbed (OT) & source of the bridge & perturbation embedding & discrete activation \\
    CellFlow~\cite{klein2025cellflow} & $50$--$100$ PCs & OT flow matching, control$\to$perturbed & source of the flow & pretrained embeddings & $-$ \\
    STATE~\cite{adduri2025state} & HVGs or embedding & one-pass set-to-set map & encoded set & learned embedding & $-$ \\
    PerturbDiff~\cite{yuan2026perturbdiff} & kernel mean embedding & diffusion from noise & distribution embedding & learned & $-$ \\
    scDFM~\cite{yu2026scdfm} & genes & flow matching from noise & control embedding & gene-identity embedding & $-$ \\
    \textbf{SHIFT (ours)} & genes & velocity flow matching, control$\to$perturbed (OT) & source of the flow; optional cross-attention & several sources, fused & hurdle head \\
    \bottomrule
  \end{tabular}
\end{table*}

\end{document}